\documentclass[aps,prl,reprint,longbibliography,nofootinbib,superscriptaddress,]{revtex4-2}

\usepackage[T1]{fontenc}
\usepackage{lmodern}
\usepackage[english]{babel}
\usepackage{graphicx}
\usepackage{rotating}
\usepackage{amsmath,amssymb,bm}
\usepackage{booktabs}
\usepackage{placeins}
\usepackage[dvipsnames,table,xcdraw]{xcolor}
\usepackage{todonotes}
\usepackage{hyperref}
\hypersetup{
    colorlinks=true,
    linkcolor=RoyalBlue,
    citecolor=ForestGreen,
    urlcolor=RoyalBlue}
\usepackage[nameinlink,capitalise]{cleveref}
\usepackage[normalem]{ulem}

\graphicspath{{figures/}}
\extrafloats{100} %

\newcommand{\event}{GW191204\_171526}
\newcommand{\cM}{\mathcal{M}}
\newcommand{\XE}{IMRPhenomXE}
\newcommand{\XAS}{IMRPhenomXAS}
\newcommand{\XP}{IMRPhenomXP}
\newcommand{\XEHM}{IMRPhenomXEHM}
\newcommand{\THM}{IMRPhenomTHM}
\newcommand{\TPHM}{IMRPhenomTPHM}
\newcommand{\TEHM}{IMRPhenomTEHM}
\newcommand{\TEPHM}{IMRPhenomTEPHM}
\newcommand{\eten}{e_{10\,\mathrm{Hz}}}
\newcommand{\BXEXAS}{\log_{10}\mathcal{B}_{\rm XE/XAS}}
\newcommand{\BXEXP}{\log_{10}\mathcal{B}_{\rm XE/XP}}
\newcommand{\headingpar}[1]{\paragraph*{#1.---}}

\newcommand{\nicholas}[1]{}
\newcommand{\toni}[1]{}
\newcommand{\sh}[1]{}
\newcommand{\maria}[1]{}
\newcommand{\ym}[1]{}
\newcommand{\jv}[1]{}
\newcommand{\joan}[1]{}
\newcommand{\unai}[1]{} 
\newcommand{\zdel}[1]{}

\newcommand{\andres}[1]{} 

\newcommand{\uib}{%
Departament de Física, Universitat de les Illes Balears, IAC3 – IEEC, Crta. Valldemossa km 7.5, E-07122 Palma, Spain
}

\newcommand{\ice}
{Institut de Ci\` encies de l'Espai (ICE, CSIC), Campus UAB, Carrer de Can Magrans s/n, 08193 Cerdanyola del Vall\`es, Spain}

\begin{document}

\title{Orbital eccentricity or detector noise? The case of \event}

\author{Unai Razkin-Zufiaur} %
\email{unai.razkin@uib.cat}
\affiliation{\uib}

\author{Antoni Ramos-Buades}
\affiliation{\uib}

\author{Nicholas Cosentino}
\affiliation{\uib}

\author{Andrés Álvarez}
\affiliation{\uib}

\author{Jorge Valencia}
\affiliation{\uib}

\author{Yumeng Xu}
\affiliation{\uib}

\author{Maria Rosselló-Sastre}
\affiliation{\uib}

\author{Joan Llobera-Querol}
\affiliation{\uib}

\author{Cecilio Garcia-Quirós}
\affiliation{\uib} 

\author{Sascha Husa}
\affiliation{\ice}
\affiliation{\uib}

\begin{abstract}

Orbital eccentricity is a key signature of dynamical binary formation, but a robust claim requires knowing how often detector noise alone mimics it. We present a framework that combines inference with independent eccentric waveform families, physical consistency tests and a calibration of the Bayes factor in real detector noise, and apply it to \event{}, a novel eccentric binary black-hole candidate with the most consistent support for orbital eccentricity in our analysis of LIGO-Virgo-KAGRA O1--O4a events (network signal-to-noise ratio, SNR, $\sim 17$). Eccentric phenomenological and effective-one-body models yield consistent source parameters with a measured orbital eccentricity $e_{\rm 10\,Hz}\sim 0.18$, and Bayes factors ($\log_{10} \mathcal{B} \sim 1.27$--$1.34$) against quasi-circular models, robust to sampler settings, priors and segment length, with an eccentricity that evolves as general relativity predicts. Real-noise injections turn this Bayes factor into a calibrated significance: only 1 of 280 quasi-circular injections reaches the observed value ($\sim 2.7\sigma$), against one in three eccentric ones. Our analysis further exposes rare noise fluctuations that mimic eccentricity and pass consistency tests. It thus establishes \event{} as a well-characterized candidate, limited by its SNR, and provides a quantitative standard for eccentricity claims in gravitational-wave events.
 \end{abstract}

\maketitle

\headingpar{Introduction}

Despite the growing number of gravitational-wave (GW) detections in the LIGO-Virgo-KAGRA (LVK) catalogs \cite{GWTC-1, GWTC-2.1, GWTC-3, GWTC-4.0, GWTC-5.0}, the formation channel of binary black holes (BBHs) remains uncertain. Common astrophysical scenarios include isolated binary evolution \cite{IsolatedTutukov, IsolatedBroekgaarden, IsolatedMink, IsolatedMandel, IsolatedHeuvel, IsolatedShao, IsolatedFragos, IsolatedMarchant, IsolatedGasFallback} and dynamical formation in dense stellar environments \cite{DynamicalSantoliquido, DynamicalKernan, DynamicalKremer}. 
GW emission circularizes binary orbits during inspiral~\cite{Peters1964}, so BBHs formed through isolated evolution are generally expected to enter the LVK band on nearly circular orbits ~\cite{Rodriguez2016, Cokelaer2009}. In dense stellar environments such as globular clusters or galactic nuclei, close encounters can drive a fraction of binaries to merge before their orbits have circularized~\cite{Samsing2017, Samsing2014, Rodriguez2018}. As a result, the detection of eccentricity in a GW signal can be a probe for the dynamical formation channel.

The growing astrophysical interest in the detection of orbital eccentricity has motivated numerous studies searching for signatures since the release of the first GW transient catalog (GWTC-1~\cite{GWTC-1}), where no evidence of eccentricity was found ~\cite{RomeroShaw2019}. Unmodelled searches for eccentric BBH mergers by the LVK in the first two~\cite{LVKEccSearchO1O2} and third~\cite{LVKEccSearchO3} observing runs found no new significant candidates beyond those identified by quasi-circular searches. GW190521\_030229 \cite{GW190521discovery} then became the first event for which an eccentric interpretation was proposed~\cite{RomeroShaw2020,Gayathri2020} and recent studies have also shown support for the eccentric hypothesis \cite{GW190521, GW190521evidence}. Later analyses with eccentric effective-one-body (EOB) models extended these studies to GWTC-2 \cite{GWTC-2.1} and GWTC-3 \cite{GWTC-3} and pointed to a small set of eccentric BBH candidates~\cite{RomeroShaw2022,Iglesias2022, Ramos-Buades:2023yhy,Gupte2025, Li:2026wel}. Beyond BBHs, several studies have reported support for eccentricity in the neutron-star--black-hole merger GW200105\_162426~\cite{GW200105discovery, Morras2026,GW200105Eccentricity,Planas2025}. More recently, the time-domain multipolar nonprecessing phenomenological model IMRPhenomTEHM~\cite{PhenomTEHM} has been applied to O1-O3 candidates \cite{PlanasO3} and to the GWTC-4.0 catalog~\cite{Xu2026}, while the time-domain multipolar EOB models SEOBNRv6EHM~\cite{SEOBNRv6EHM} and its spin-precessing extension SEOBNRv6EPHM~\cite{SEOBNRv6EPHM} have been applied to a subset of eccentric candidates from the O1--O4 LVK observing runs~\cite{Pompili2026, SEOBNRv6EPHM}. So far, all of them have shown only mild eccentricity support and/or contain data quality issues. 

Nevertheless, in the first systematic analysis of the O1--O4a events with an inspiral-merger-ringdown (IMR) frequency-domain eccentric model, \XE~\cite{IMRPhenomXE}, 
\event{} stands out as the event with the most consistent support for eccentricity across waveform models~\cite{Razkin2026} for which no data-quality issues have been reported. While this work was in preparation, we became aware of an independent analysis of \event{} \cite{EsigmahmEvidence} with the eccentric, aligned-spin, higher-mode model \textsc{ESIGMAHM}~\cite{ESIGMAHM}. Here we present a dedicated study of \event{}. We infer its source parameters with several independent eccentric waveform models, test the robustness of the result to the analysis settings and check that the eccentricity evolves with frequency as general relativity predicts. We then inject numerical-relativity (NR) and model waveforms in zero, Gaussian and real detector noise to assess both the accuracy of the models and the Bayes factor expected in this region of parameter space. Finally, we calibrate the observed Bayes factor by injecting quasi-circular (QC) and eccentric signals into real detector noise around the event. This last step shows that consistency across models and robustness to analysis choices are not by themselves sufficient to establish eccentricity at the SNR of current detections.
\headingpar{Event and analysis}\phantomsection\label{sec:event_analysis}

\event{} is a relatively low-mass BBH with detector-frame masses $m_1 \simeq 14\,M_\odot$ and $m_2 \simeq 9\,M_\odot$~\cite{GWTC-3}. It was observed by LIGO Hanford (H1) and LIGO Livingston (L1) with a matched-filter network SNR $\rho_{\rm mf}\simeq 17$~\cite{GWTC-3}. At this total mass ($M_{\rm tot}\approx22.7\,M_\odot$) the signal spends $\sim 5$\,s and $\sim 79$ orbits ($\sim 160$ GW cycles) in band above 20\,Hz (estimated from the C01:IMRPhenomXPHM posterior samples of GWTC-3~\cite{GWTC-3}), so the data contains a long inspiral, providing enough orbits to test the eccentricity hypothesis accurately where eccentricity is largest. 

We perform Bayesian parameter estimation with the \textsc{dynesty}~\cite{dynesty} nested sampler in \textsc{Bilby}~\cite{Bilby} with the acceptance-walk method, using 2 independent random seeds, and unless otherwise specified we use $n_{\rm live}=1000$ live points. New points are drawn with Markov chains whose length is adapted to reach on average $n_{\rm accept}=60$ accepted steps, up to a maximum of \texttt{maxmcmc}$=5000$ steps. The likelihood is integrated from $f_{\rm low}= 20$\,Hz, up to $f_{\rm max}=1792$\,Hz, waveforms are generated from $f_{\rm min}=10$\,Hz, and eccentricity $e$ and mean anomaly $l$ are defined at $f_{\rm ref}=10$\,Hz. The sampling frequency is 4096\,Hz and we marginalize over time and distance. Our default eccentricity prior is uniform, $\eten\in[0,0.4]$, which covers the eccentricities where all our eccentric models are reliable and lies well above the eccentricity posterior (Supplemental Material, \cref{sm:robustness}) and mean anomaly prior is uniform, $l\in[0,2\pi)$. The remaining priors are set to be the same as in GWOSC, with minimal manual intervention thanks to the \textsc{PE-Automator} framework~\cite{xu2025}. We employ framefiles from GWOSC, same Bilby configuration files, power spectral densities (PSDs), and calibration envelopes. Nested sampling also provides the evidence $\mathcal{Z}_{\rm A}=p(d\,|\,{\rm A})$ of the data $d$ under the hypothesis that the signal is described by waveform model A. We compare two models A and B through the Bayes factor $\mathcal{B}_{\rm A/B}=\mathcal{Z}_{\rm A}/\mathcal{Z}_{\rm B}$, and quote $\log_{10}\mathcal{B}_{\rm A/B}$, with positive values favouring A. The quoted uncertainties are the statistical errors of the nested-sampling evidence estimates.

In order to assess the impact of waveform systematics on \event{} we employ different eccentric waveform models within the phenomenological~\cite{Ajith2007, PhenomXAS, Estelles2021, PhenomXHM, PhenomXPHM, PhenomTHM, PhenomTPHM, NRTidalv3} and effective-one-body (EOB)~\cite{BuonannoDamour1999, BuonannoDamour2000, CaoHan2017, TEOBResumSDali, SEOBNRv4EHM, TEOBResumSDaliPrec, TEOBResumSDaliGeneric, SEOBNRv6EHM, SEOBNRv6EPHM} waveform families. Within the phenomenological waveform models, we use both frequency-domain (the nonprecessing-spin \XE~\cite{IMRPhenomXE} and IMRPhenomXEHM~\cite{PhenomXEHM} models), and time-domain models (the nonprecessing-spin IMRPhenomTEHM \cite{PhenomTEHM} and the precessing-spin IMRPhenomTEPHM~\cite{PhenomTEPHM} models), while within the EOB formalism we employ the multipolar nonprecessing-spin SEOBNRv5EHM~\cite{SEOBNRv5EHM, Gamboa:2024imd} model.

As QC counterparts, we employ within the phenomenological family (within the \textsc{phenomxpy} package~\cite{Phenomxpy}), the frequency-domain nonprecessing-spin IMRPhenomXHM~\cite{PhenomXHM}, and precessing-spin IMRPhenomXPHM~\cite{PhenomXPHM} models, as well as the time-domain nonprecessing-spin IMRPhenomTHM~\cite{PhenomTHM} and the precessing-spin IMRPhenomTPHM~\cite{PhenomTPHM} models. Additionally, within the EOB family, we use the QC nonprecessing SEOBNRv5HM~\cite{SEOBNRv5HM} and precessing-spin SEOBNRv5PHM~\cite{SEOBNRv5PHM} models. Posterior samples for \event{} are available on Zenodo~\cite{DataRelease}; injection results are available upon request.

Given the event's relatively low total mass, we adopt \XE{} as our flagship model, the most computationally efficient eccentric IMR waveform model, formulated in the frequency domain for the dominant $(2,2)$ mode and nonprecessing spins. Its high efficiency enables large scale injections and testing settings, and it is used together with the QC nonprecessing-spin IMRPhenomXAS \cite{PhenomXAS}, and precessing-spin IMRPhenomXP~\cite{PhenomXPHM} counterpart models. We denote the corresponding Bayes factors by $\BXEXAS$ and $\BXEXP$, respectively. For the other families, each eccentric model is compared with its QC counterparts.

\headingpar{Evidence for eccentricity}

\begin{figure}
    \centering
    \includegraphics[width=\columnwidth]{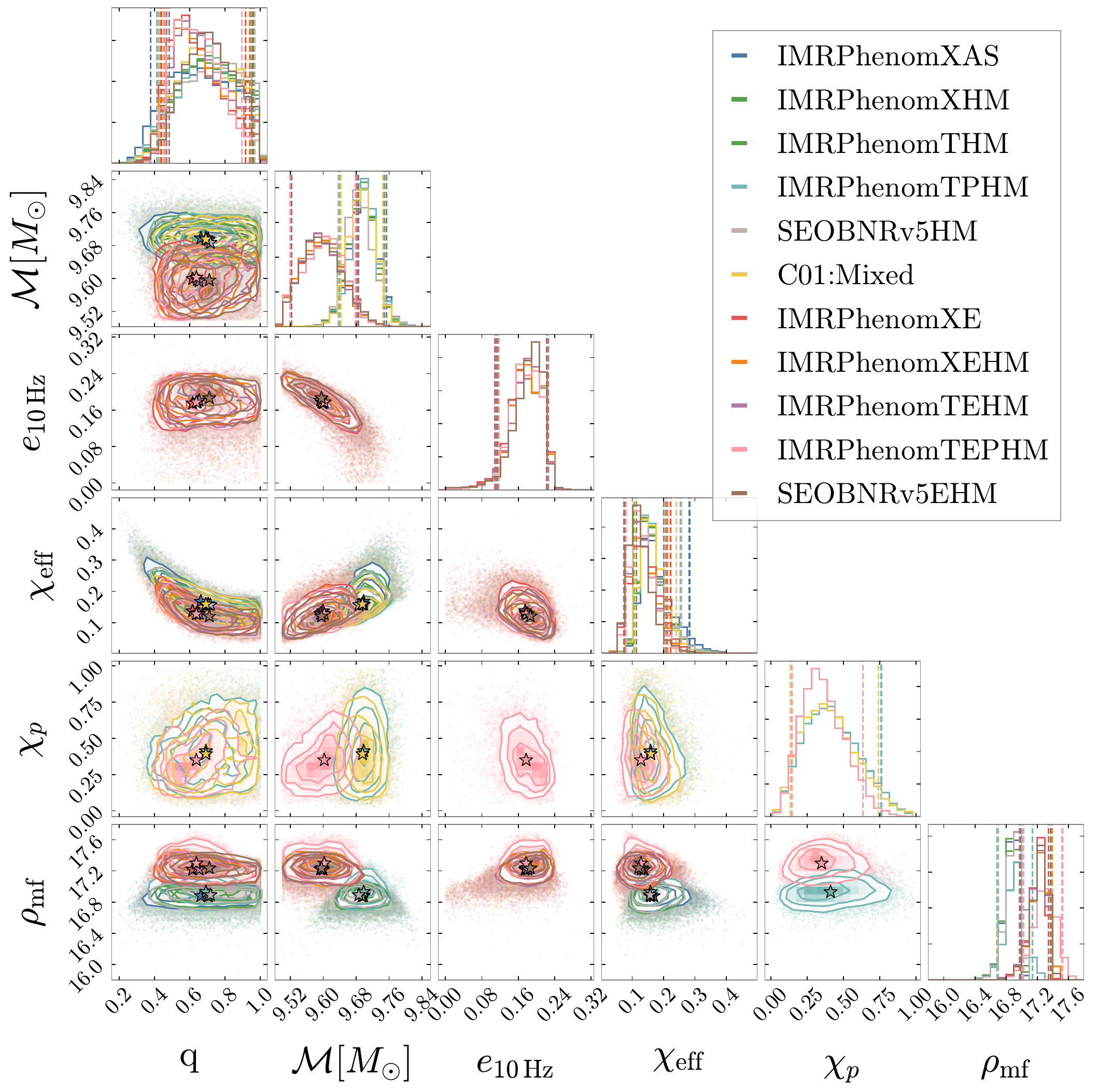}
    \caption{Posterior distributions of the mass ratio $q=m_2/m_1\leq1$, the detector-frame chirp mass $\cM$, the eccentricity $\eten$, the effective inspiral spin $\chi_{\rm eff}$ \cite{Ajith2011,Santamaria2010}, the effective precessing-spin parameter $\chi_p$ \cite{Schmidt2015} and the network matched-filter SNR $\rho_{\rm mf}$ of \event{}, for the eccentric models, their QC counterparts and the C01:Mixed samples of the LVK O3 catalog~\cite{GWTC-3}. The dashed vertical lines mark the 90\% credible intervals; stars indicate the medians. $\eten$ is shown only for the eccentric models and $\chi_p$ only for the precessing ones. $\rho_{\rm mf}$ is not available for C01:Mixed. Our parameters are defined at $f_{\rm ref}=10$\,Hz, the C01 ones at 20\,Hz.
    }
    \label{fig:corner}
\end{figure}

The eccentric aligned-spin hypothesis analysed with \XE{} is favoured over the QC aligned-spin hypothesis, $\BXEXAS = 1.27 \pm 0.10$, as well as over the QC precessing-spin hypothesis, $\BXEXP = 1.08 \pm 0.10$, and the eccentricity posterior has no support for zero values, $\eten = 0.18^{+0.05}_{-0.07}$ (\cref{fig:corner}). This means the data are $\sim 19$ times more likely under the eccentric than the QC hypothesis, i.e., positive evidence for eccentricity~\cite{Kass1995}. It is the highest among the O1--O4a events of Ref.~\cite{Razkin2026} without reported data-quality issues, almost four times that of the next, GW200208\_222617 ($\BXEXAS = 0.71 \pm 0.11$), and is only exceeded by the glitch-affected GW200129\_065458 ($4.15 \pm 0.15$).

The preference for the eccentric hypothesis is consistent throughout different waveform models and families: IMRPhenomXEHM, IMRPhenomTEHM, IMRPhenomTEPHM and SEOBNRv5EHM, each compared with its own QC counterparts, give $\log_{10}\mathcal{B}$ between 1.0 and 1.4 and $\eten \simeq 0.18$--$0.19$. As for the rest of source properties, all the eccentric models show close agreement in the inferred parameters, and so do the QC models (\cref{fig:corner} and \cref{tab:models_all}). The consistency is remarkable, especially considering their different constructions, the range of distinct physical effects and levels of complexity. %

Moreover, according to \TEPHM{} results, the measured eccentricity remains consistent despite the inclusion of spin precession in the model, while at the same time the value of the effective precessing-spin parameter \cite{Schmidt2015} ($\chi^{\text{TEPHM}}_{p ;\, \rm 10\,Hz} = 0.35^{+0.28}_{-0.20}$) matches the official LVK precession models' mixed results from O3, $\chi^{\text{C01:Mixed}}_{p ;\, \rm 20\,Hz} = 0.39^{+0.35}_{-0.26}$~\cite{GWTC-3}. The $\chi^{\text{TEPHM}}_{p}$ results are consistent with LVK also for $f_{\rm{ref}}=20\,\rm{Hz}$ (see Supplemental Material \mbox{\cref{sm:models}}). We observe no degeneracies on $e_{\rm 10\, Hz}$ and $\chi_p$ with the data showing at most a slight preference for spin precession $\log_{10}\mathcal{B}_{\rm XP/XAS} \lesssim 0.26$.

\headingpar{Robustness}
\label{subsec: Robustness}
We repeat the \XE{}, \XAS{} and \XP{} analyses changing one setting (detectors, segment length, sampler settings and priors) at a time (details in the Supplemental Material, \cref{sm:robustness}). 
\emph{Detectors:} L1-only and H1-only analyses give $\eten = 0.16^{+0.06}_{-0.11}$ and $0.13^{+0.11}_{-0.11}$, wider than the network result as expected from their lower SNR ($\rho^{\rm{H1}}_{\rm mf} \approx 10.3$ and $\rho^{\rm{L1}}_{\rm mf}\approx 13.8$), but peaking at the same eccentricity. The Bayes factor is $\BXEXAS = 0.46 \pm 0.08$ in L1 alone and $-0.16 \pm 0.07$ in H1 alone (\cref{tab:robustness}),   a negative value is expected at this SNR even for an eccentric signal, as the injection below show. H1 nevertheless contributes to the preference of the eccentric hypothesis: the network Bayes factor, $1.27$, is well above the L1-only one, and the network maximum-likelihood (maxL) eccentric template gains $\Delta\ln\mathcal{L} = 2.7$ in H1 (or $2.2$ in the single detector analysis) compared to the QC (the gain in L1 is $3.8$). However, the likelihood gain is offset by the Occam penalty \cite{BayesFactorOccam} of the two eccentric parameters, which results in a smaller Bayes factor in H1 alone.

\vspace{0.1cm}

\emph{Data quality and segment length:} 
The 8\,s segment ($-6$\,s to $+2$\,s from the trigger) that we use, as GWTC-3~\cite{GWTC-3}, contains the $\sim 5$\,s that the inspiral spends above 20\,Hz, where the likelihood integration starts. Above 10\,Hz, the inspiral spends $\sim 29$\,s, we check that the segment does not truncate the part of the signal that drives the measurement by analysing 8, 16 and 32\,s of data. We use only L1 data since H1 contains a glitch at $t \simeq -9.5$\,s (outside the standard 8\,s segment). The results remain unchanged: $\eten = 0.161$, $0.163$ and $0.164$ (medians) and $\BXEXAS = 0.40$--$0.46$ (see Supplemental Material, \cref{fig:segments}).

\emph{Sampler settings:} To verify that the results are converged, we repeat the analyses with a higher resolution than our default settings. First, we increase the number of live points, $n_{\rm live}$, to 1500 and 2000, which samples the prior volume more densely. Second, with $n_{\rm live}=2000$, we increase the maximum chain length, \texttt{maxmcmc}, from 5000 to 20000. In all cases the Bayes factors are consistent with the default run within the evidence uncertainties, with $\BXEXAS$ between 1.14 and 1.32 and $\BXEXP$ between 1.03 and 1.12, and the eccentricity posterior is unchanged, $\eten = 0.17^{+0.05}_{-0.07}$ (\cref{tab:robustness}).
 
\emph{Priors:} First, since in the standard analysis the \XE{} chirp-mass posterior approaches the lower prior bound, $\mathcal{M}\geq 9.5\,M_\odot$, we also repeat the \XE{} and \XAS{} and \XP{} analyses with a wider prior, $\mathcal{M}\in[8, 9.9]\,M_\odot$. Both the Bayes factor, $\BXEXAS = 1.24 \pm 0.10$, and the eccentricity, $\eten = 0.18^{+0.05}_{-0.07}$, remain unchanged (\cref{tab:robustness}). Second, we have analysed the event with a log-uniform eccentricity prior ($\mathrm{LogUniform}(10^{-4}, 0.4)$), which puts more weight on small eccentricities, the preference remains, $\BXEXAS = 0.72 \pm 0.10$ and $\BXEXP = 0.52 \pm 0.10$, and the posterior keeps its peak at $\eten \simeq 0.17$ but acquires a tail with support down to $\eten = 0$, $\eten = 0.15^{+0.06}_{-0.15}$. Every other eccentric model retains a positive $\log_{10} \mathcal{B}$ against both the aligned-spin ($0.33$--$0.72$) and the precessing ($0.36$--$0.66$) QC counterparts, with $\eten$ medians of $0.14$--$0.16$ (see Supplemental Material \cref{fig:ecclogu} and \cref{tab:GW191204_171526_ecc_prior_all_models}). 

\emph{Eccentricity evolution:} We perform a similar analysis as Ref.~\cite{Bhat_2025} to check whether the eccentricity evolution in the data is consistent with general relativity (GR). The observed eccentricity measured only from the data above $f_{\rm ref}=25$--$40$\,Hz (every 5\,Hz) agrees at 68\% credibility with the expected one at $f_{\rm ref}$ using all the data (Supplemental Material, \cref{sm:eect} and \cref{fig:eect}).

\headingpar{NR injections}
To assess the accuracy of the eccentric waveform models in a region as close to the event's maxL parameters as possible, two NR simulations from the SXS catalog~\cite{SXS2025} are injected at the event's network SNR, in zero noise and in three stretches of real noise, analysed with the event's settings (Supplemental Material, \cref{sm:injections}). For the QC SXS:BBH:1412 simulation, \XE{} finds no eccentricity and $\BXEXAS < 0$ in every realisation. The other parameters are all recovered except for the chirp mass in one real-noise realisation. For the eccentric SXS:BBH:2530 simulation, \XE{} recovers the injected eccentricity in every realisation and the other parameters except $\chi_{\rm eff}$ or $\mathcal{M}$ and $q$ in two real-noise realisations, which \XAS{} also misses. $\BXEXAS$, although higher than for the QC one, remains negative; injections with A+ PSDs~\cite{T2000012} show that this is set by the SNR (\cref{tab:nr_injections,tab:nr_injections_psd}).

\headingpar{Model injections}
Model injections allow us to further test the accuracy of \XE{}. All signals are injected with the event's PSDs and analysed following the same methodology as the event (see Supplemental Material, \cref{tab:model_injections,fig:false_alarm_all}). As eccentric signals, we inject (i) the maxL parameters of the \TEHM{} analysis of the event with two different time-domain models, \TEHM{} and SEOBNRv5EHM, and (ii) the \XE{} maxL template. As QC controls, we inject the \THM{} and \TPHM{} maxL templates. Each signal is injected in zero noise, in Gaussian noise (one realisation for the eccentric signals and three for the QC ones) and in real noise 64\,s after the event. Finally, we repeat the \TEHM{} injections with the luminosity distance reduced such that the optimal network SNR is $\rho = 70$ (see Supplemental Material, \cref{sm:injections}).

\begin{figure}
    \centering
    \includegraphics[width=\columnwidth]{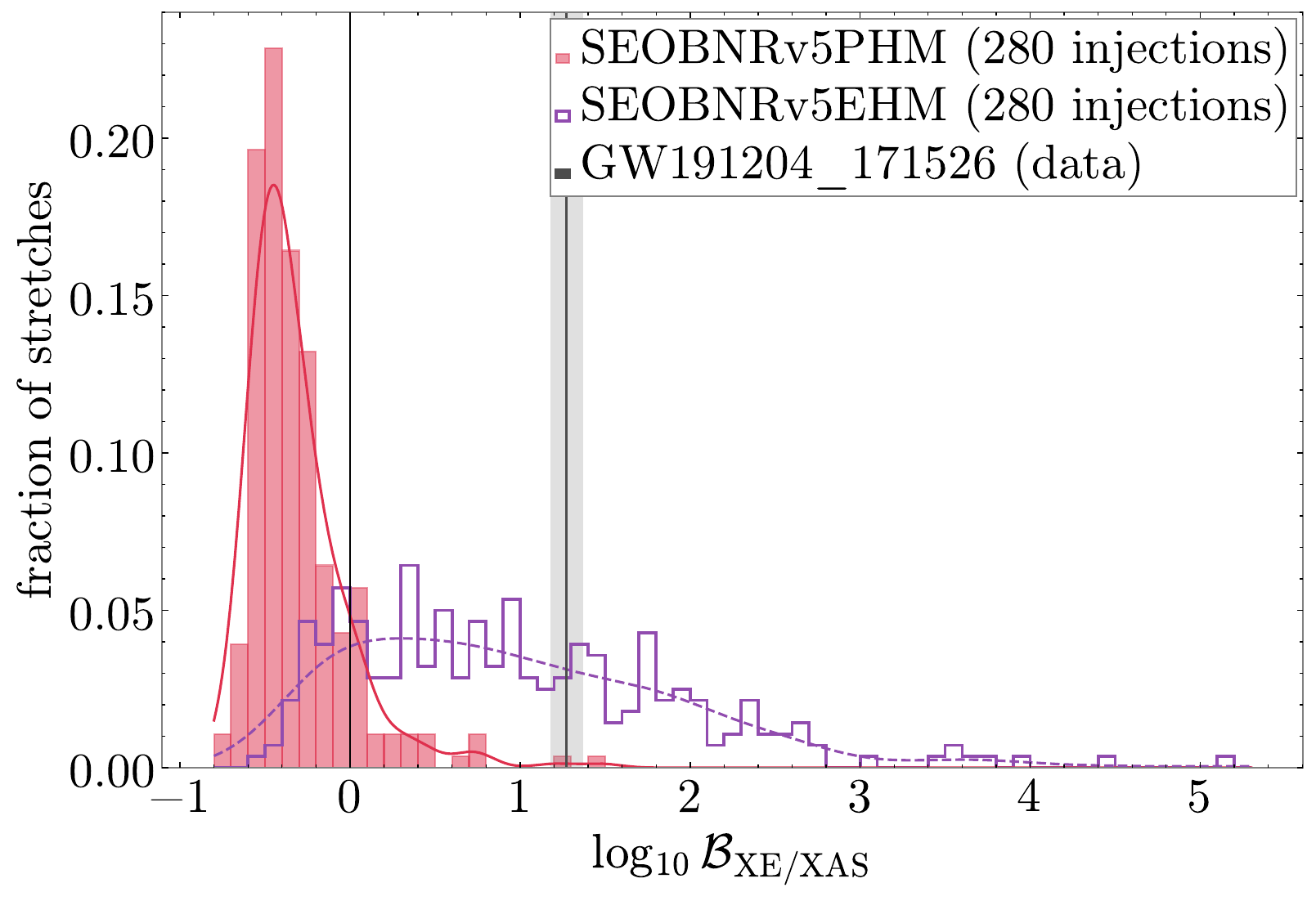}
    \caption{Distribution of $\BXEXAS$ for QC (SEOBNRv5PHM) and eccentric (SEOBNRv5EHM) signals injected in real noise around \event, and recovered with \XE{} and \XAS{}. The vertical line corresponds to the $\BXEXAS$ of the \event{} analysis and the grey shaded region to its statistical error. Solid red (QC) and purple dashed (eccentric) curves are Gaussian KDEs of each distribution, used to estimate the probabilities of \cref{tab:false_alarm_tehm}.}
    \label{fig:false_alarm}
\end{figure}

The signal injections behave similarly to the NR ones, consistent with the models being accurate in this region of parameter space. In eccentric zero-noise realisations, \XE{} recovers the injected eccentricity within its 90\% credible interval, but $\BXEXAS$ is compatible with zero, between $-0.04$ and $0.14$. The QC signal injections give lower values: $-0.62$ and $-0.56$ in zero noise, and between $-0.62$ and $-0.07$ over all noise realisations. Hence, at this SNR a Bayes factor close to zero or slightly negative is not against the eccentric hypothesis, since the eccentric signal still raises $\BXEXAS$ by $\sim 0.5$ with respect to a QC one. However, it indicates that at this SNR eccentricity is only marginally distinguishable from zero, and that the eccentric signal alone does not explain the observed $\BXEXAS = 1.27$, so that most of it must come from the particular noise realisation. Real noise indeed spreads the eccentric Bayes factors upwards as shown in the significance study below (\mbox{\cref{fig:false_alarm}}). Finally, the Bayes factor grows rapidly with the SNR: the \TEHM{} injections at $\rho = 70$ give $\BXEXAS \sim 16$--$17.5$ in all three noise configurations.

\headingpar{Significance}

To estimate how often detector noise alone produces a preference for the eccentric hypothesis as large as the observed one, we inject a QC precessing-spin signal, the maxL SEOBNRv5PHM template of the analysis of \event{}, into 300 consecutive 8\,s stretches of real H1 and L1 noise between $-20$\,min and $+21$\,min from the event (leaving out the $\pm32$\,s around it), and analyse each one with \XE{} and \XAS{} as we analyse \event{}. We leave out 20 stretches with a loud glitch in the analysis segment identified by \textsc{pycWB}~\cite{pycWB}. As a control, we repeat the study injecting the eccentric maxL SEOBNRv5EHM template ($\eten = 0.21$) in the same 300 stretches, 280 of which remain after removing the glitched ones. For SEOBNRv5EHM we change the chirp mass prior from the default to $\mathcal{M} \in [9.0, 10.0]$ to avoid railing. We also analyse all the injections with \XP{}. In addition, we analyse another set of 94 QC and 94 eccentric injections recovering with \TEHM{} and \THM{} to check that the analysis is not biased by unmodelled higher-order modes (see Supplemental Material \cref{sm:significance}). The stacked posteriors of the injections are centred on the injected parameters (Supplemental Material, \cref{fig:stacked_corner}).

We define the false-positive probability as the fraction of QC injections ($H_{\rm qc}$) whose Bayes factor is at least as large as the observed one, $P_{\rm qc} = P(\Lambda \geq \Lambda_{\rm obs}\mid H_{\rm qc})$, with $\Lambda=\BXEXAS$, and $P_{\rm ecc} = P(\Lambda \geq \Lambda_{\rm obs}\mid H_{\rm ecc})$ the corresponding fraction under eccentric injections ($H_{\rm ecc}$). Since only one or two QC injections exceed the observed value, these fractions are limited by counting statistics, so we also estimate them with a Gaussian kernel-density estimate (KDE) of each distribution. 
 \Cref{fig:false_alarm} shows the resulting distributions (false-positive probabilities in Supplemental Material, \cref{tab:false_alarm_tehm}). Only 1 of the 280 QC injections reaches $\BXEXAS \geq 1.27$ ($P_{\rm qc} = 0.0036$), against 95 of the 280 eccentric ones ($P_{\rm ecc}=0.34$): a Bayes factor like the observed one is $\approx 95$ times more likely for an eccentric signal ($\approx$ 78 with the KDE). Lowering the threshold by the sampling error of the observed value, to $\BXEXAS \geq 1.18$, gives $P_{\rm qc} = 0.007$ against $P_{\rm ecc} = 0.36$, a ratio of $\approx$ 51 ($\approx$ 66 with the KDE). %

In the \XE{} comparison against \XP{} we see a shift to negative Bayes factors in the QC precessing injections (as expected), however the ratio is conserved $\approx 50$--$70$. For the more expensive \TEHM{} and \THM{}, only 94 QC and eccentric injections have been analysed so far, giving a ratio of $\approx 29$--$54$, which has not yet converged (Supplemental Material, \cref{fig:false_alarm_models} and \cref{tab:false_alarm_tehm}).

The two QC injections closest to the event, with $\BXEXAS = 1.48 \pm 0.10$ and $1.20 \pm 0.10$, contain no glitch, but unlike the event the second fails the eccentricity evolution test. Notably, the first one (FA\_sub36) passes the single detector analysis and the eccentricity evolution test (see Supplemental Material, \cref{sm:outliers} and \cref{tab:outliers}). More generally, when noise makes \XE{} preferred for a QC signal, it does so at $\eten \simeq 0.10$--$0.25$, close to the event's value, so the eccentricity posterior alone cannot tell them apart (Supplemental Material, \cref{fig:eccentricity_posteriors}).

The ratio of the exceedance probabilities defined above, $R \equiv P_{\rm ecc}/P_{\rm qc} \sim 50$--$95$, quantifies the relative frequency of such large Bayes factors under the two injection scenarios, but it should not be interpreted as a Bayes factor or as the posterior odds for the observed data. In particular, it is computed with two fixed templates (the maxL SEOBNRv5PHM and SEOBNRv5EHM), rather than with signals drawn from astrophysical populations. %

Finally, the evidence presented here is not sufficient to claim the detection of an eccentric signal. Such a claim would, in addition, need to account for the selection bias. Since \event{} was selected among the detected events without reported glitches of Ref.~\cite{Razkin2026}, the relevant quantity would be the probability that any of them reaches such a Bayes factor by chance, a probability higher than $P_{\rm qc}$. Estimating the selection bias would require a much larger injection campaign, covering the source parameters and noise conditions of all the analysed events, which is beyond the scope of this work (see Supplemental Material, \cref{sm:SelectionEffects}).

\headingpar{Conclusions}

In this work we have assessed systematically the significance of eccentricity claims, based on event-specific injections into real detector noise that quantify how often noise can mimic eccentricity. We have analyzed the BBH merger \event{}, which shows the most consistent novel support for eccentricity in a first systematic analysis of the O1--O4a events with an IMR frequency-domain eccentric model \XE{}~\cite{Razkin2026}. 

The event has a long inspiral ($\sim 79$ orbits above 20\,Hz), no data-quality issues were reported, and it was observed by the two LIGO detectors with a network SNR of $\sim 17$. It has positive Bayesian evidence in favour of eccentricity when compared both to the QC, aligned-spin baseline, $\BXEXAS = 1.27 \pm 0.10$, and to the precessing one, $\BXEXP = 1.08 \pm 0.10$. Both Bayes factors and all posteriors (including the eccentricity one) are remarkably consistent across all the eccentric models. The preference is robust to priors, sampler settings, segment length and choice of detectors, 
with the eccentricity evolving with frequency as predicted by general relativity~\cite{Bhat_2025}.

NR and model injections validate our models in the region of parameter space close to the event. In zero noise, eccentric injections give $\BXEXAS$ compatible with zero, but $\simeq 0.5$ above QC ones, so most of the observed $\BXEXAS = 1.27$ must come from the noise realisation. In real noise, we see an upward spread of the eccentric Bayes factors, and at $\rho = 70$ the Bayes factor grows to $\sim 16$--$17.5$. Whether such a Bayes factor would be significant would, however, require a significance real-noise study at that SNR.

With injections into real detector noise around the event, we quantify how often QC and eccentric signals reach a Bayes factor as large as the observed one: $0.4$--$0.7\%$ of QC injections and $34$--$36\%$ of eccentric ones do, i.e. it is $\sim 50$--$95$ times more likely for an eccentric signal. This probability is not the odds ratio, since it uses a single fixed template per hypothesis rather than astrophysical populations.

In summary, the eccentric interpretation of \event{} is consistently supported by independent eccentric waveform models and is robust to different analysis choices. However, at the SNR of the event the statistical significance is moderate. Future work on this event could quantify the selection bias of identifying it within a large catalog and explore in more detail the astrophysical implications of the eccentricity constraints.

Beyond this event, our study provides a methodology for assessing eccentricity claims in gravitational-wave observations: inference with independent eccentric waveform models, consistency checks across analysis choices, and a significance study with injections into real detector noise. Applied to louder candidates in O4 and beyond, where the statistical significance can be considerably higher, the presented procedure can turn the moderate evidence found here into a confident detection of orbital eccentricity.

\begin{acknowledgments}

\headingpar{Acknowledgements}

This work was supported by the Universitat de les Illes Balears (UIB) with funds from the Programa de Foment de la Recerca i la Innovació de la UIB 2024-2026 (supported by the yearly plan of the Tourist Stay Tax ITS2023-086); the Spanish Agencia Estatal de Investigación grants PID2022-138626NB-I00, PID2024-157460NA-I00, RED2024-153978-E, RED2024-153735-E, funded by MICIU/AEI/10.13039/501100011033 and the ERDF/EU; and the Comunitat Autònoma de les Illes Balears through the Conselleria d'Educació i Universitats with funds from the European Union - European Regional Development Fund (ERDF) (SINCO2022/18146 - Plataforma HiTech-IAC3-BIO).

The authors gratefully acknowledge the supercomputing resources provided by the Balearic Islands Centre for Supercomputing and AI (BSAI). The authors thankfully acknowledge the computer resources at Picasso and the technical support provided by Barcelona Supercomputing Center (BSC) through grants No. AECT-2025-3-0009, AECT-2025-3-0015, AECT-2025-3-0027, AECT-2025-3-0033, from the Red Española Supercomputación (RES). The authors thank the Supercomputing and Bioinnovation Center (SCBI) of the University of Malaga for their provision of computational resources and technical support.

U. Razkin-Zufiaur and A. Álvarez were supported by the Veni research programme which is (partly) financed by the Dutch Research Council (NWO) under the grant VI.Veni.222.396; acknowledges support from the Spanish Agencia Estatal de Investigación grant  PID2024-157460NA-I00 and PID2022-138626NB-I00 funded by MICIU/AEI/10.13039/501100011033 and the ERDF/EU; are supported by the Spanish Ministerio de Ciencia, Innovación y Universidades (Beatriz Galindo, BG23/00056) and cofinanced by UIB. They are also supported by a predoctoral contract of the FPI2025 programme (ref. FPI2025\_020, FPI2025\_021, respeactively) funded by the Conselleria d'Educació i Universitats (Direcció General d'Universitats, Recerca i Ensenyaments Artístics Superiors) of the Government of the Balearic Islands and co-funded by the European Union through the European Social Fund Plus (ESF+), ESF+ Programme of the Balearic Islands 2021-2027. 

M. Rosselló-Sastre and J. Valencia were supported by the Spanish Ministry of Universities, grants FPU21/05009 and FPU22/02211, respectively.

Y. Xu was supported by the INVESTIGA@UIB programme of the Universitat de les Illes Balears (UIB), co-funded by the 2023 Sustainable Tourism Promotion Plan (ITS2023-086 – Research Promotion Programme).

J. Llobera-Querol was supported by the Conselleria d'Educació i Universitats del Govern de les Illes Balears via FPI-CAIB doctoral grant FPI\_093\_2022.

A. Ramos-Buades and N. Cosentino are supported by the Veni research programme which is (partly) financed by the Dutch Research Council (NWO) under the grant VI.Veni.222.396; acknowledges support from the Spanish Agencia Estatal de Investigación grant PID2024-157460NA-I00; and the Spanish Ministerio de Ciencia, Innovación y Universidades (Beatriz Galindo, BG23/00056), co-financed by UIB.

This research has made use of data or software obtained from the Gravitational Wave Open Science Center (gwosc.org), a service of the LIGO Scientific Collaboration, the Virgo Collaboration, and KAGRA. This material is based upon work supported by NSF's LIGO Laboratory which is a major facility fully funded by the National Science Foundation, as well as the Science and Technology Facilities Council (STFC) of the United Kingdom, the Max-Planck-Society (MPS), and the State of Niedersachsen/Germany for support of the construction of Advanced LIGO and construction and operation of the GEO600 detector. Additional support for Advanced LIGO was provided by the Australian Research Council. Virgo is funded, through the European Gravitational Observatory (EGO), by the French Centre National de Recherche Scientifique (CNRS), the Italian Istituto Nazionale di Fisica Nucleare (INFN) and the Dutch Nikhef, with contributions by institutions from Belgium, Germany, Greece, Hungary, Ireland, Japan, Monaco, Poland, Portugal, Spain. KAGRA is supported by Ministry of Education, Culture, Sports, Science and Technology (MEXT), Japan Society for the Promotion of Science (JSPS) in Japan; National Research Foundation (NRF) and Ministry of Science and ICT (MSIT) in Korea; Academia Sinica (AS) and National Science and Technology Council (NSTC) in Taiwan.

During the preparation of this work the authors used Claude solely to assist with language editing of the manuscript and with the post-processing of the analysis results into figures and their formatting. The scientific content, analyses and results are entirely produced by the authors; all AI-assisted output was reviewed and edited by the authors, who take full responsibility for the content of this publication.
 \end{acknowledgments}

\bibliographystyle{apsrev4-2}
\bibliography{bib/Waveform_models,bib/Eccentricity_theory,bib/GWTC,bib/Eccentric_evidence,bib/Post_Newtonian,bib/Consistency_check,bib/Extra,bib/gwtc_glitch_substraction,bib/SXScatalogue,bib/EOB_phenom_formalism}

\clearpage
\onecolumngrid
\appendix
\begin{center}
\textbf{\large Supplemental Material}
\end{center}

\setcounter{secnumdepth}{1}
\setcounter{section}{0}
\renewcommand{\thesection}{S\arabic{section}}
\setcounter{figure}{0}
\renewcommand{\thefigure}{S\arabic{figure}}
\setcounter{table}{0}
\renewcommand{\thetable}{S\arabic{table}}

\section{Posteriors of all models}
\label{sm:models}
\Cref{tab:models_all} lists the posteriors of every waveform model we used, together with the GWTC-3 C01:Mixed release~\cite{GWTC-3}. Phenomenological models sample the source properties at $f_{\rm ref}=10$\,Hz. SEOBNRv5EHM also samples at 10\,Hz (at the starting frequency of the waveform, $f_{\rm min}=f_{\rm ref}$). The GWTC-3 C01:Mixed source properties are given at 20\,Hz. All eccentric models recover consistent eccentricities, $\eten\simeq0.18$. However, each eccentric model uses its own definition of eccentricity, so this agreement is only a rough comparison across families. To compare the five eccentric models on the same footing, we map 2000 posterior samples of each run to the waveform-based, gauge-independent eccentricity $e_{\rm gw}$ through the \textsc{gw\_eccentricity} package ~\cite{RamosBuades2022, Shaikh_2023, Shaikh_2025} using only the $(2,2)$ mode at an orbit-averaged frequency of 20\,Hz. All eccentric models give $e_{\rm gw}(20\,{\rm Hz})\simeq0.09$, as does an independent \XE{} run that samples the eccentricity directly at $f_{\rm ref}=20$\,Hz. Hence, when using a common waveform-based definition the phenomenological and effective-one-body families agree in the measurement of eccentricity.

Other source properties are in close agreement in the inferred parameters for the eccentric models, see \cref{tab:models_all}. Notably, we observe lower chirp mass values for the eccentric models ($\mathcal{M}\sim 9.60\,M_\odot$) when compared with the quasi-circular (QC) ones ($\mathcal{M}\sim9.70\,M_\odot$), as expected from the correlation between eccentricity and chirp mass~\cite{Favata2022}, and a tighter constraint on the mass ratio. Through its correlation with $\cM$, the effective inspiral spin $\chi_{\rm eff}$ is also slightly shifted towards lower values, while the eccentric models recover a higher network matched-filter SNR, $\rho_{\rm mf}\sim17.2$ against $\sim16.9$ for the QC ones (\cref{fig:corner} and \cref{tab:models_all}).

Regarding spin precession, \TEPHM{} recovers the same eccentricity as the aligned-spin eccentric models, $\eten = 0.18^{+0.05}_{-0.06}$, together with an effective precessing-spin parameter~\cite{Schmidt2015} $\chi_p = 0.35^{+0.28}_{-0.20}$, consistent with the values of its QC counterpart \TPHM{}, $\chi_p = 0.41^{+0.35}_{-0.27}$, and of GWTC-3 C01:Mixed, $\chi_p = 0.39^{+0.35}_{-0.26}$~\cite{GWTC-3}. Since the parameters of our runs are defined at $f_{\rm ref}=10$\,Hz and those of C01:Mixed at 20\,Hz, we have repeated the \TEPHM{} analysis with $f_{\rm ref}=20$\,Hz, finding $\chi_p = 0.37^{+0.34}_{-0.24}$, in closer agreement with the C01:Mixed result. Moreover, the data shows at most a slight preference for precession: the \TEPHM{} against \TEHM{} Bayes factor is $\log_{10}\mathcal{B}_{\rm TEPHM/TEHM} = 0.01 \pm 0.11$, and the QC precessing against QC aligned-spin $\log_{10}\mathcal{B}$ in \cref{tab:models_all} range from $\approx -0.03$ to $0.26$. Hence, we find no degeneracy between eccentricity and $\chi_p$ for this event, since the inferred eccentricity does not change when spin precession is included and the inferred $\chi_p$ does not change when eccentricity is included, and the precessing-spin hypothesis is not significantly favoured over the nonprecessing-spin one. Therefore, the preference for eccentricity does not originate from unmodelled spin precession.  

\begin{sidewaystable*}
\centering
\small
\setlength{\tabcolsep}{3pt}
\renewcommand{\arraystretch}{1.3}
\caption[Posterior medians and 90\% credible intervals for GW191204\_171526 obtained with all waveform models.]{Posterior medians and 90\% credible intervals for GW191204\_171526 obtained with different waveform models. C01:Mixed is extracted from the public GWTC-3 data release~\cite{GWTC-3}. The parameters are the detector-frame component masses $m_1 \geq m_2$, the mass ratio $q = m_2/m_1$ and the detector-frame chirp mass $\mathcal{M}$; the dimensionless spin components along the orbital angular momentum $\chi_{1z}$ and $\chi_{2z}$; the effective precessing-spin parameter $\chi_p$~\cite{Schmidt2015} (precessing models only); the eccentricity at 10\,Hz $e_{10\,\mathrm{Hz}}$ (eccentric models only); the luminosity distance $d_L$; the angle $\theta_{\rm JN}$ between the total angular momentum and the line of sight; the reference phase $\phi$; the declination $\delta$ and right ascension $\alpha$; the polarization angle $\psi$; the network matched-filter SNR $\rho_{\rm mf}$; and the log-likelihood $\log\mathcal{L}$. Spins, $e_{10\,\mathrm{Hz}}$ and $\phi$ are defined at $f_{\rm ref} = 10$\,Hz in our runs and at 20\,Hz in C01:Mixed. Model names are abbreviated as XAS = IMRPhenomXAS, THM = IMRPhenomTHM, XHM = IMRPhenomXHM, v5HM = SEOBNRv5HM, TPHM = IMRPhenomTPHM, XP = IMRPhenomXP, v5PHM = SEOBNRv5PHM, XPHM = IMRPhenomXPHM, XE = IMRPhenomXE, TEHM = IMRPhenomTEHM, v5EHM = SEOBNRv5EHM, XEHM = IMRPhenomXEHM, TEPHM = IMRPhenomTEPHM and C01 = GWTC-3 C01:Mixed. The $\log_{10}\mathcal{B}$ rows show the $\log_{10}$ Bayes factors of each model against the QC aligned-spin ($\mathcal{B}_{\cdot/\mathrm{QCAS}}$) and QC precessing ($\mathcal{B}_{\cdot/\mathrm{QCP}}$) reference models of its own family, indicated in the row ``QCAS/QCP''. The QC aligned-spin models are the baseline and are not compared, and the QC precessing models are only compared with their aligned-spin counterparts. For \XE{}, $\log_{10}\mathcal{B}_{\cdot/\mathrm{QCAS}}$ and $\log_{10}\mathcal{B}_{\cdot/\mathrm{QCP}}$ are the $\BXEXAS$ and $\BXEXP$ of the main text. The last row gives the $\log_{10}$ signal-versus-noise Bayes factor $\mathcal{B}_{\mathrm{S/N}}$ of each model; all our runs share the same data and noise evidence, so the difference between two columns is the $\log_{10}$ Bayes factor between those models; All $\log_{10}$ Bayes factors are shaded in green, with darker cells for larger values; the shading of the $\mathcal{B}_{\mathrm{S/N}}$ row is scaled independently of that of the $\log_{10}\mathcal{B}_{\mathrm{QCAS}}$ and $\log_{10}\mathcal{B}_{\mathrm{QCP}}$ rows. Bayes factors are not available for C01:Mixed.}
\label{tab:models_all}
\resizebox{\ifdim\width>\textheight\textheight\else\width\fi}{!}{%
\begin{tabular}{lcccccccccccccc}
\toprule
 & \multicolumn{4}{c}{QC aligned spin} & \multicolumn{4}{c}{QC precessing} & \multicolumn{5}{c}{Eccentric} & GWTC-3 \\
\cmidrule(lr){2-5}\cmidrule(lr){6-9}\cmidrule(lr){10-14}\cmidrule(lr){15-15}
 & XAS & THM & XHM & v5HM & TPHM & XP & v5PHM & XPHM & XE & TEHM & v5EHM & XEHM & TEPHM & C01 \\
\midrule
$m_1\,[M_{\odot}]$ & $13.7^{+4.9}_{-2.4}$ & $13.3^{+4.0}_{-1.9}$ & $13.3^{+4.1}_{-2.0}$ & $13.2^{+4.3}_{-1.9}$ & $13.4^{+4.2}_{-2.0}$ & $14.3^{+4.3}_{-2.8}$ & $13.7^{+3.5}_{-2.3}$ & $14.0^{+3.7}_{-2.4}$ & $14.1^{+2.8}_{-2.6}$ & $13.7^{+2.6}_{-2.3}$ & $13.1^{+2.9}_{-1.8}$ & $13.8^{+2.8}_{-2.4}$ & $13.9^{+2.6}_{-2.2}$ & $13.4^{+3.8}_{-2.0}$ \\
$m_2\,[M_{\odot}]$ & $9.1^{+1.8}_{-2.1}$ & $9.4^{+1.5}_{-1.9}$ & $9.4^{+1.6}_{-2.0}$ & $9.5^{+1.5}_{-2.1}$ & $9.3^{+1.6}_{-2.0}$ & $8.8^{+2.0}_{-1.8}$ & $9.1^{+1.7}_{-1.7}$ & $9.0^{+1.7}_{-1.7}$ & $8.7^{+1.9}_{-1.3}$ & $9.0^{+1.8}_{-1.3}$ & $9.3^{+1.5}_{-1.6}$ & $8.9^{+1.8}_{-1.4}$ & $8.8^{+1.6}_{-1.3}$ & $9.3^{+1.5}_{-1.8}$ \\
$q$ & $0.66^{+0.30}_{-0.29}$ & $0.70^{+0.26}_{-0.27}$ & $0.70^{+0.26}_{-0.28}$ & $0.72^{+0.25}_{-0.29}$ & $0.69^{+0.26}_{-0.28}$ & $0.61^{+0.32}_{-0.24}$ & $0.66^{+0.28}_{-0.23}$ & $0.64^{+0.27}_{-0.23}$ & $0.62^{+0.30}_{-0.18}$ & $0.65^{+0.29}_{-0.18}$ & $0.71^{+0.24}_{-0.23}$ & $0.64^{+0.30}_{-0.19}$ & $0.64^{+0.26}_{-0.18}$ & $0.69^{+0.25}_{-0.26}$ \\
$\mathcal{M}\,[M_{\odot}]$ & $9.70^{+0.06}_{-0.06}$ & $9.69^{+0.05}_{-0.06}$ & $9.70^{+0.05}_{-0.06}$ & $9.69^{+0.06}_{-0.05}$ & $9.70^{+0.05}_{-0.06}$ & $9.70^{+0.05}_{-0.06}$ & $9.68^{+0.07}_{-0.05}$ & $9.70^{+0.05}_{-0.06}$ & $9.60^{+0.08}_{-0.08}$ & $9.59^{+0.09}_{-0.07}$ & $9.60^{+0.09}_{-0.07}$ & $9.60^{+0.08}_{-0.08}$ & $9.60^{+0.08}_{-0.08}$ & $9.70^{+0.05}_{-0.05}$ \\
$\chi_{1z}$ & $0.23^{+0.23}_{-0.29}$ & $0.21^{+0.23}_{-0.27}$ & $0.21^{+0.25}_{-0.28}$ & $0.21^{+0.23}_{-0.30}$ & $0.20^{+0.23}_{-0.29}$ & $0.20^{+0.18}_{-0.25}$ & $0.19^{+0.21}_{-0.27}$ & $0.21^{+0.21}_{-0.29}$ & $0.19^{+0.18}_{-0.20}$ & $0.16^{+0.19}_{-0.21}$ & $0.16^{+0.24}_{-0.22}$ & $0.18^{+0.18}_{-0.22}$ & $0.14^{+0.24}_{-0.22}$ & $0.16^{+0.21}_{-0.27}$ \\
$\chi_{2z}$ & $0.10^{+0.49}_{-0.43}$ & $0.10^{+0.45}_{-0.38}$ & $0.10^{+0.47}_{-0.43}$ & $0.10^{+0.48}_{-0.40}$ & $0.11^{+0.47}_{-0.39}$ & $0.12^{+0.48}_{-0.33}$ & $0.10^{+0.47}_{-0.37}$ & $0.11^{+0.49}_{-0.39}$ & $0.05^{+0.40}_{-0.33}$ & $0.08^{+0.37}_{-0.33}$ & $0.07^{+0.40}_{-0.39}$ & $0.06^{+0.38}_{-0.33}$ & $0.12^{+0.43}_{-0.42}$ & $0.16^{+0.43}_{-0.35}$ \\
$\chi_p$ & -- & -- & -- & -- & $0.41^{+0.35}_{-0.27}$ & $0.42^{+0.36}_{-0.27}$ & $0.43^{+0.35}_{-0.28}$ & $0.48^{+0.35}_{-0.30}$ & -- & -- & -- & -- & $0.35^{+0.28}_{-0.20}$ & $0.39^{+0.35}_{-0.26}$ \\
$e_{10\,\mathrm{Hz}}$ & -- & -- & -- & -- & -- & -- & -- & -- & $0.18^{+0.05}_{-0.07}$ & $0.18^{+0.04}_{-0.07}$ & $0.19^{+0.04}_{-0.07}$ & $0.18^{+0.05}_{-0.06}$ & $0.18^{+0.05}_{-0.06}$ & -- \\
$d_L\,[\mathrm{Mpc}]$ & $607^{+216}_{-259}$ & $632^{+202}_{-254}$ & $660^{+194}_{-262}$ & $657^{+198}_{-265}$ & $626^{+198}_{-230}$ & $607^{+198}_{-227}$ & $631^{+200}_{-232}$ & $640^{+187}_{-234}$ & $614^{+196}_{-253}$ & $644^{+181}_{-252}$ & $659^{+176}_{-258}$ & $661^{+172}_{-256}$ & $610^{+184}_{-223}$ & $647^{+195}_{-247}$ \\
$\theta_{\mathrm{JN}}\,[\mathrm{rad}]$ & $1.65^{+1.24}_{-1.41}$ & $2.06^{+0.87}_{-1.83}$ & $2.04^{+0.91}_{-1.84}$ & $1.98^{+0.97}_{-1.77}$ & $1.87^{+1.03}_{-1.62}$ & $2.07^{+0.80}_{-1.81}$ & $1.10^{+1.80}_{-0.87}$ & $1.05^{+1.84}_{-0.81}$ & $1.80^{+1.09}_{-1.55}$ & $1.20^{+1.72}_{-0.98}$ & $2.15^{+0.79}_{-1.93}$ & $0.95^{+1.97}_{-0.75}$ & $1.12^{+1.72}_{-0.84}$ & $2.26^{+0.66}_{-2.00}$ \\
$\phi\,[\mathrm{rad}]$ & $3.15^{+2.80}_{-2.82}$ & $3.16^{+2.79}_{-2.87}$ & $3.11^{+2.87}_{-2.80}$ & $3.13^{+2.82}_{-2.80}$ & $3.19^{+2.76}_{-2.88}$ & $2.99^{+2.96}_{-2.70}$ & $3.32^{+2.65}_{-2.98}$ & $2.95^{+3.03}_{-2.66}$ & $3.24^{+2.73}_{-2.92}$ & $3.07^{+2.90}_{-2.77}$ & $3.17^{+2.82}_{-2.88}$ & $3.23^{+2.74}_{-2.93}$ & $3.10^{+2.85}_{-2.76}$ & $3.08^{+2.78}_{-2.68}$ \\
$\delta\,[\mathrm{rad}]$ & $-0.45^{+0.76}_{-0.30}$ & $-0.51^{+0.79}_{-0.25}$ & $-0.47^{+0.75}_{-0.28}$ & $-0.47^{+0.78}_{-0.28}$ & $-0.48^{+0.69}_{-0.27}$ & $-0.52^{+0.76}_{-0.23}$ & $-0.41^{+0.66}_{-0.34}$ & $-0.42^{+0.64}_{-0.34}$ & $-0.47^{+0.64}_{-0.28}$ & $-0.46^{+0.61}_{-0.29}$ & $-0.51^{+0.70}_{-0.24}$ & $-0.42^{+0.64}_{-0.33}$ & $-0.45^{+0.61}_{-0.30}$ & $-0.54^{+0.93}_{-0.21}$ \\
$\alpha\,[\mathrm{rad}]$ & $1.19^{+1.69}_{-0.49}$ & $1.27^{+1.10}_{-0.57}$ & $1.21^{+1.18}_{-0.50}$ & $1.22^{+1.31}_{-0.52}$ & $1.19^{+0.96}_{-0.48}$ & $1.26^{+0.99}_{-0.55}$ & $1.13^{+1.07}_{-0.43}$ & $1.12^{+1.07}_{-0.41}$ & $1.15^{+0.93}_{-0.43}$ & $1.13^{+0.86}_{-0.40}$ & $1.20^{+0.83}_{-0.48}$ & $1.11^{+0.95}_{-0.40}$ & $1.12^{+0.81}_{-0.40}$ & $1.28^{+1.96}_{-0.55}$ \\
$\psi\,[\mathrm{rad}]$ & $1.58^{+1.41}_{-1.42}$ & $1.63^{+1.31}_{-1.43}$ & $1.64^{+1.31}_{-1.43}$ & $1.64^{+1.31}_{-1.46}$ & $1.63^{+1.31}_{-1.43}$ & $1.57^{+1.43}_{-1.43}$ & $1.66^{+1.27}_{-1.45}$ & $1.64^{+1.30}_{-1.44}$ & $1.56^{+1.40}_{-1.39}$ & $1.70^{+1.21}_{-1.45}$ & $1.62^{+1.34}_{-1.44}$ & $1.58^{+1.38}_{-1.42}$ & $1.64^{+1.22}_{-1.36}$ & $1.65^{+1.31}_{-1.46}$ \\
\midrule
$\rho_{\rm mf}$ & $16.9^{+0.1}_{-0.2}$ & $16.9^{+0.1}_{-0.2}$ & $16.9^{+0.1}_{-0.2}$ & $16.9^{+0.1}_{-0.2}$ & $16.9^{+0.2}_{-0.2}$ & $17.0^{+0.2}_{-0.2}$ & $17.0^{+0.2}_{-0.2}$ & $17.0^{+0.2}_{-0.2}$ & $17.2^{+0.1}_{-0.2}$ & $17.2^{+0.1}_{-0.2}$ & $17.2^{+0.1}_{-0.3}$ & $17.2^{+0.2}_{-0.3}$ & $17.3^{+0.2}_{-0.3}$ & -- \\
$\log\mathcal{L}$ & $125.7^{+2.6}_{-4.3}$ & $125.9^{+2.6}_{-4.4}$ & $126.3^{+2.6}_{-4.6}$ & $126.3^{+2.6}_{-4.4}$ & $127.0^{+3.6}_{-4.7}$ & $127.4^{+3.1}_{-4.8}$ & $127.5^{+3.7}_{-4.7}$ & $128.1^{+3.9}_{-4.8}$ & $131.7^{+3.1}_{-5.1}$ & $132.0^{+3.1}_{-5.1}$ & $132.2^{+3.1}_{-5.2}$ & $132.3^{+3.3}_{-5.2}$ & $133.3^{+3.9}_{-5.4}$ & $138.2^{+4.5}_{-5.1}$ \\
\midrule
\midrule
QCAS/QCP & -- & -- & -- & -- & THM & XAS & v5HM & XHM & XAS/XP & THM/TPHM & v5HM/v5PHM & XHM/XPHM & THM/TPHM & -- \\
\midrule
$\log_{10}\mathcal{B}_{\cdot/\mathrm{QCAS}}$ & -- & -- & -- & -- & \cellcolor{black!40!green!8} $-0.03 \pm 0.09$ & \cellcolor{black!40!green!21} $0.19 \pm 0.09$ & \cellcolor{black!40!green!12} $0.04 \pm 0.08$ & \cellcolor{black!40!green!24} $0.26 \pm 0.10$ & \cellcolor{black!40!green!83} $1.27 \pm 0.10$ & \cellcolor{black!40!green!85} $1.32 \pm 0.10$ & \cellcolor{black!40!green!86} $1.33 \pm 0.08$ & \cellcolor{black!40!green!83} $1.27 \pm 0.10$ & \cellcolor{black!40!green!86} $1.34 \pm 0.10$ & -- \\
$\log_{10}\mathcal{B}_{\cdot/\mathrm{QCP}}$ & -- & -- & -- & -- & -- & -- & -- & -- & \cellcolor{black!40!green!72} $1.08 \pm 0.10$ & \cellcolor{black!40!green!87} $1.35 \pm 0.10$ & \cellcolor{black!40!green!84} $1.29 \pm 0.09$ & \cellcolor{black!40!green!68} $1.02 \pm 0.10$ & \cellcolor{black!40!green!88} $1.37 \pm 0.10$ & -- \\
\midrule
\midrule
$\log_{10}\mathcal{B}_{\mathrm{S/N}}$ & \cellcolor{black!30!green!13} $47.78 \pm 0.07$ & \cellcolor{black!30!green!10} $47.72 \pm 0.07$ & \cellcolor{black!30!green!11} $47.74 \pm 0.07$ & \cellcolor{black!30!green!14} $47.81 \pm 0.06$ & \cellcolor{black!30!green!8} $47.69 \pm 0.07$ & \cellcolor{black!30!green!23} $47.97 \pm 0.07$ & \cellcolor{black!30!green!17} $47.85 \pm 0.06$ & \cellcolor{black!30!green!25} $48.00 \pm 0.07$ & \cellcolor{black!30!green!83} $49.06 \pm 0.07$ & \cellcolor{black!30!green!83} $49.05 \pm 0.07$ & \cellcolor{black!30!green!88} $49.14 \pm 0.06$ & \cellcolor{black!30!green!81} $49.01 \pm 0.07$ & \cellcolor{black!30!green!83} $49.06 \pm 0.08$ & -- \\
\bottomrule
\end{tabular}}
\end{sidewaystable*}
\section{Robustness checks}
\label{sm:robustness}
We repeat the standard \XE{} analysis changing one setting at a time: the detectors (analysed individually), the segment length (increasing it to 16\,s and 32\,s), the sampler settings (increasing the number of live points, $n_{\rm live}$, and the maximum number of Markov Chain Monte Carlo (MCMC) walks, \texttt{maxmcmc}) the eccentricity (uniform and log-uniform priors) and the bounds of the chirp-mass priors. We also run \XAS{} and \XP{} with the same settings, except for the eccentricity prior, which does not apply to QC models, and recompute the Bayes factors against them. Finally, we also perform the eccentricity evolution test from Ref. \cite{Bhat_2025}. All the results are summarized in \Cref{tab:robustness}. 

\begin{table*}[htbp]
\centering
\small
\renewcommand{\arraystretch}{1.25}
\caption{Robustness of the \XE{} analysis of \event. Each row changes one setting of the standard run (first row: H1\,+\,L1, 8\,s segment, likelihood from 20\,Hz, uniform eccentricity prior, $\mathcal{M}\in[9.5,\,9.9]\,M_\odot$). Posterior medians and 90\% credible intervals; $\eten$ is the eccentricity at $f_{\rm ref}=10$\,Hz, $\mathcal{M}$ the detector-frame chirp mass, $q=m_2/m_1\leq1$ the mass ratio, $\chi_{\rm eff}$ the effective inspiral spin and $\rho_{\rm mf}^{\rm net}$ the matched-filter SNR (single-detector SNR in the L1- and H1-only rows); the Bayes factors are computed against \XAS{} and \XP{} runs with the same data and sampler settings, with the evidence errors added linearly.}
\label{tab:robustness}
\begin{tabular}{llccccccc}
\toprule
 & Setting & $\eten$ & $\mathcal{M}\,[M_\odot]$ & $q$ & $\chi_{\rm eff}$ & $\rho_{\rm mf}^{\rm net}$ & $\BXEXAS$ & $\BXEXP$ \\
\midrule
 & Standard (8s) & $0.18^{+0.05}_{-0.07}$ & $9.60^{+0.08}_{-0.08}$ & $0.62^{+0.30}_{-0.18}$ & $0.14^{+0.09}_{-0.06}$ & $17.22^{+0.13}_{-0.24}$ & $1.27 \pm 0.10$ & $1.08 \pm 0.10$ \\
\midrule
Detectors & L1 only (8s) & $0.16^{+0.06}_{-0.11}$ & $9.63^{+0.10}_{-0.10}$ & $0.67^{+0.27}_{-0.25}$ & $0.14^{+0.11}_{-0.06}$ & $13.82^{+0.14}_{-0.31}$ & $0.46 \pm 0.08$ & $0.51 \pm 0.08$ \\
 & H1 only (8s) & $0.13^{+0.11}_{-0.11}$ & $9.60^{+0.11}_{-0.08}$ & $0.63^{+0.33}_{-0.29}$ & $0.15^{+0.14}_{-0.08}$ & $10.29^{+0.19}_{-0.31}$ & $-0.16 \pm 0.07$ & $-0.16 \pm 0.07$ \\
\midrule
Segment (L1) & 16\,s & $0.16^{+0.06}_{-0.11}$ & $9.63^{+0.10}_{-0.09}$ & $0.66^{+0.30}_{-0.23}$ & $0.14^{+0.10}_{-0.07}$ & $13.82^{+0.15}_{-0.29}$ & $0.40 \pm 0.08$ & $0.44 \pm 0.08$ \\
 & 32\,s & $0.16^{+0.06}_{-0.12}$ & $9.63^{+0.10}_{-0.10}$ & $0.66^{+0.30}_{-0.24}$ & $0.14^{+0.11}_{-0.07}$ & $13.82^{+0.16}_{-0.30}$ & $0.45 \pm 0.08$ & $0.47 \pm 0.08$ \\
 & 32\,s, $f_{\rm low}=10$\,Hz & $0.15^{+0.07}_{-0.11}$ & $9.64^{+0.10}_{-0.11}$ & $0.64^{+0.30}_{-0.23}$ & $0.14^{+0.10}_{-0.07}$ & $13.86^{+0.35}_{-0.38}$ & $0.35 \pm 0.10$ & $0.20 \pm 0.10$ \\
\midrule
Sampler & $n_{\rm live}=1500$ & $0.17^{+0.05}_{-0.06}$ & $9.60^{+0.08}_{-0.08}$ & $0.62^{+0.30}_{-0.18}$ & $0.14^{+0.09}_{-0.06}$ & $17.21^{+0.13}_{-0.24}$ & $1.32 \pm 0.08$ & $1.12 \pm 0.08$ \\
 & $n_{\rm live}=2000$ & $0.17^{+0.05}_{-0.07}$ & $9.61^{+0.08}_{-0.08}$ & $0.61^{+0.32}_{-0.18}$ & $0.14^{+0.09}_{-0.06}$ & $17.21^{+0.12}_{-0.24}$ & $1.19 \pm 0.07$ & $1.03 \pm 0.07$ \\
 & $n_{\rm live}=2000$, \texttt{maxmcmc}$=20000$ & $0.17^{+0.05}_{-0.07}$ & $9.60^{+0.09}_{-0.08}$ & $0.62^{+0.32}_{-0.19}$ & $0.14^{+0.09}_{-0.06}$ & $17.20^{+0.13}_{-0.25}$ & $1.14 \pm 0.07$ & $1.03 \pm 0.07$ \\
\midrule
Prior & $\eten\sim$ log-uniform & $0.15^{+0.06}_{-0.15}$ & $9.63^{+0.09}_{-0.09}$ & $0.61^{+0.32}_{-0.19}$ & $0.15^{+0.09}_{-0.06}$ & $17.17^{+0.16}_{-0.34}$ & $0.72 \pm 0.10$ & $0.52 \pm 0.10$ \\
 & $\mathcal{M}\in[8,\,9.9]\,M_\odot$ & $0.18^{+0.05}_{-0.07}$ & $9.59^{+0.09}_{-0.10}$ & $0.59^{+0.31}_{-0.16}$ & $0.14^{+0.09}_{-0.07}$ & $17.19^{+0.15}_{-0.25}$ & $1.24 \pm 0.10$ & $1.19 \pm 0.10$ \\
\bottomrule
\end{tabular}
\end{table*}

\begin{figure}[h]
    \centering
    \includegraphics[width=0.6\textwidth]{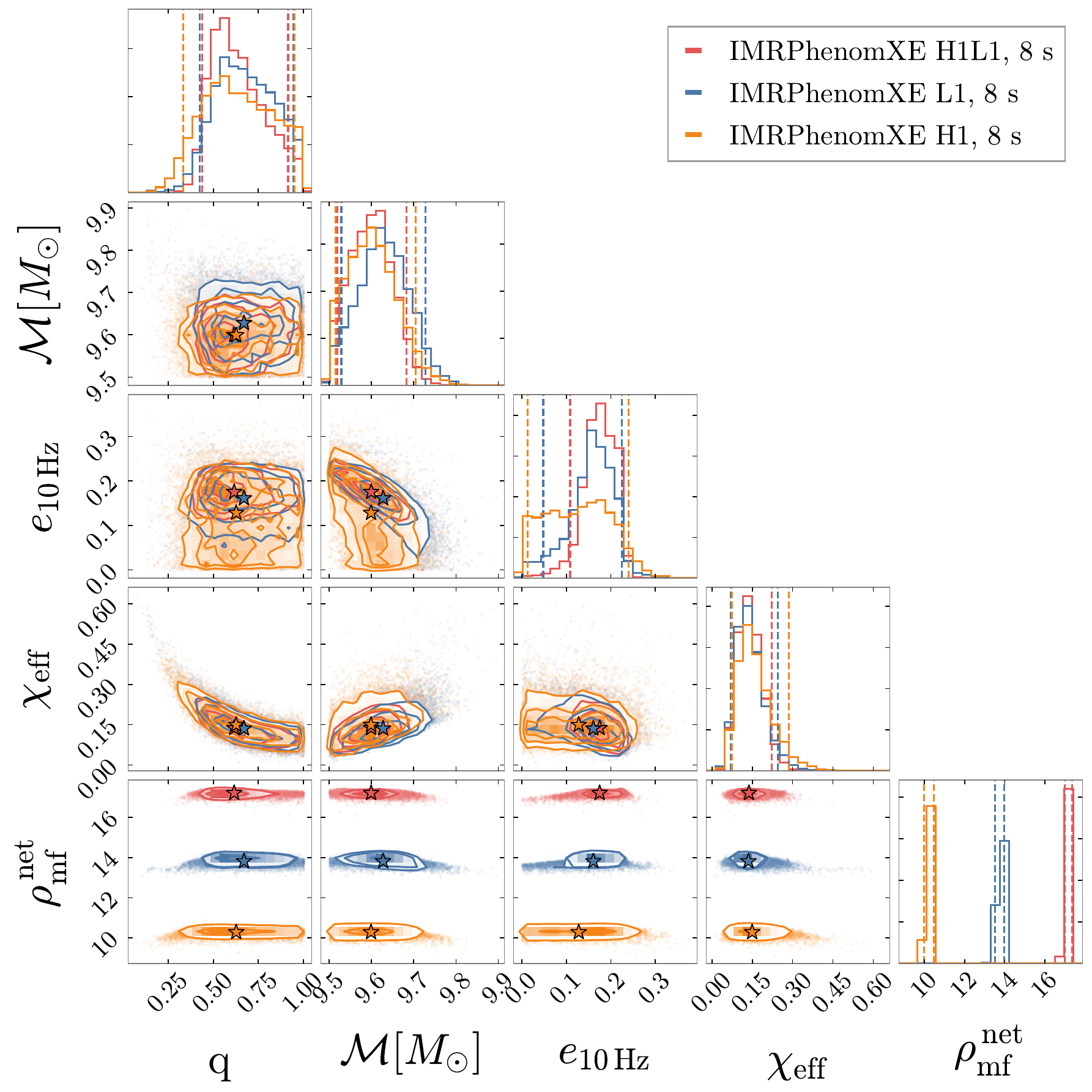}
    \caption{\event: \XE{} posteriors from the H1\,+\,L1 network and from each LIGO detector alone, with 8\,s segments (90\% credible regions). Shown are the mass ratio $q=m_2/m_1\leq1$, the detector-frame chirp mass $\cM$, the eccentricity $\eten$ at $f_{\rm ref}=10$\,Hz, the effective inspiral spin $\chi_{\rm eff}$ and the matched-filter SNR $\rho_{\rm mf}$ of each analysis (network SNR for H1\,+\,L1, single-detector SNR otherwise). Dashed lines in the one-dimensional panels mark the 90\% credible intervals and stars the medians.}
    \label{fig:detectors}
\end{figure}

\paragraph*{Detectors.}
H1-only and L1-only analyses on the standard 8\,s segment (\cref{fig:detectors}) peak at the same eccentricity as the network analysis but are broader, as expected from their smaller matched-filter SNRs ($\rho_{\rm mf}\sim 10.3$ in H1 and $13.8$ in L1). The Bayes factors of the single-detector analyses differ, however: $\BXEXAS=0.46\pm0.08$ in L1 alone and $-0.16\pm0.07$ in H1 alone. In H1 alone the data do not prefer either hypothesis. H1 nevertheless contributes to the network preference: the network Bayes factor ($1.27$) is well above the L1-only one, and the network maximum-likelihood (maxL) eccentric template gains $\Delta\ln\mathcal{L}=2.7$ over the QC one in H1 and 3.8 in L1 (in the H1-only analysis, the gain in H1 is 2.2).

\paragraph*{Segment length and low-frequency cutoff.}

\begin{figure}[h]
    \centering
    \includegraphics[width=\textwidth]{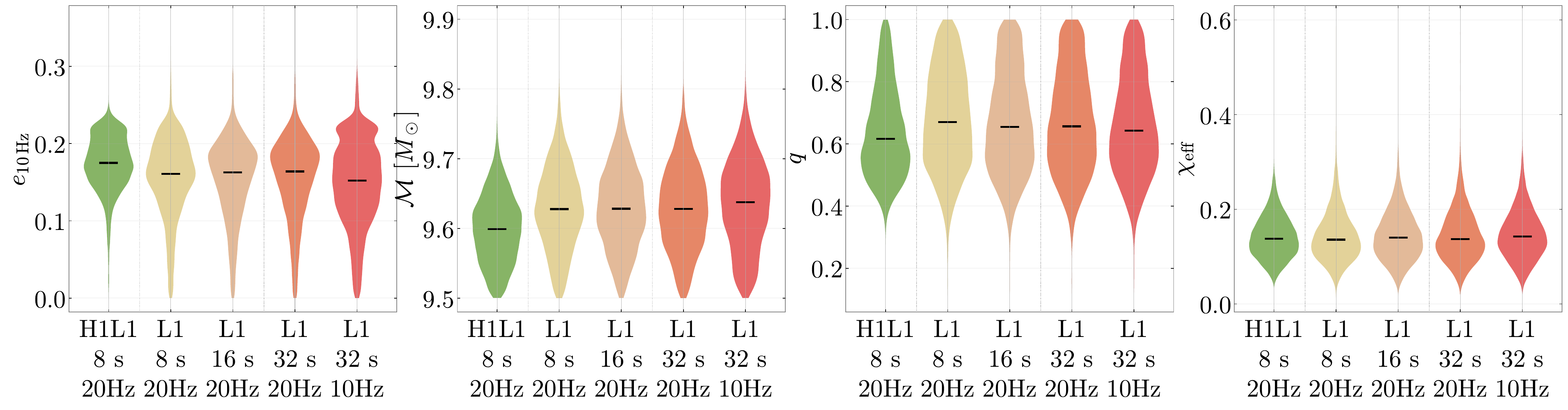}
    \caption{\XE{} posteriors with L1 segments of 8\,s, 16\,s and 32\,s with the likelihood integrated from 20\,Hz, and with the 32\,s segment and the likelihood integrated from 10\,Hz, against the standard H1\,+\,L1, 8\,s
    analysis. Violins show the posteriors of $\eten$, $\cM$, $q$ and $\chi_{\rm eff}$, and horizontal black lines their medians; $\eten$ is the eccentricity at $f_{\rm ref}=10$\,Hz, $\cM$ the detector-frame chirp mass, $q=m_2/m_1\leq1$ the mass ratio and $\chi_{\rm eff}$ the effective inspiral spin. All segments end at the same time, so longer segments add data before the merger. The L1 posteriors do not change with the segment length or the low-frequency cutoff and are consistent with the network analysis.}
    \label{fig:segments}
\end{figure}

The standard segment starts 6\,s before the trigger. The signal, above 20\,Hz (the lower bound of the likelihood integration), spends $\sim 5$\,s before the trigger. However, the signal spends $\sim 29$\,s above 10\,Hz. Thus, we check that this truncation does not bias the result by re-analysing the event with 16\,s and 32\,s segments (\cref{fig:segments}). These longer segments include a glitch in H1 $\sim9.5$\,s before the trigger, outside the standard 8\,s segment. To avoid it, we use only the glitch-free L1 data and compare with the L1-only 8\,s analysis. The posteriors and Bayes factors do not change with respect to the 8\,s long L1-only detector analysis ($\eten \sim 0.16$ and $\BXEXAS = 0.40$--$0.46$ in all three, see \Cref{tab:robustness}). These runs integrate the likelihood from 20\,Hz, so the 10--20\,Hz band never enters. We therefore repeated the 32\,s L1 analyses with the likelihood starting at 10\,Hz and the waveform starting at 5\,Hz (reference frequency remains the same $f_{\rm ref}=10Hz$). The eccentricity remains consistent, $\eten = 0.15^{+0.07}_{-0.11}$, and the SNR barely increases ($\rho_{\rm mf}\sim 13.9$). The 10--20\,Hz band therefore neither changes the measured eccentricity nor adds support for it. The $\log_{10}$ Bayes factors against \XAS{} with the same settings give $\BXEXAS = 0.35\pm0.10$ (\cref{tab:robustness}), while the L1-only 8\,s segment gives $0.46\pm0.08$. 

\paragraph*{Sampler convergence.}
To test the convergence of the sampler, we first increased the number of live points from $n_{\rm live}=1000$ to 1500 and 2000 and then, with $n_{\rm live}=2000$, the maximum chain length from \texttt{maxmcmc}$=5000$ to 20000. This gives $\BXEXAS$ between $1.14 \pm 0.07$ and $1.32 \pm 0.08$ and $\BXEXP$ between $1.03 \pm 0.07$ and $1.12 \pm 0.08$. These values are consistent with the standard run within the quoted evidence errors. %

\begin{figure}[h]
    \centering
    \includegraphics[width=\textwidth]{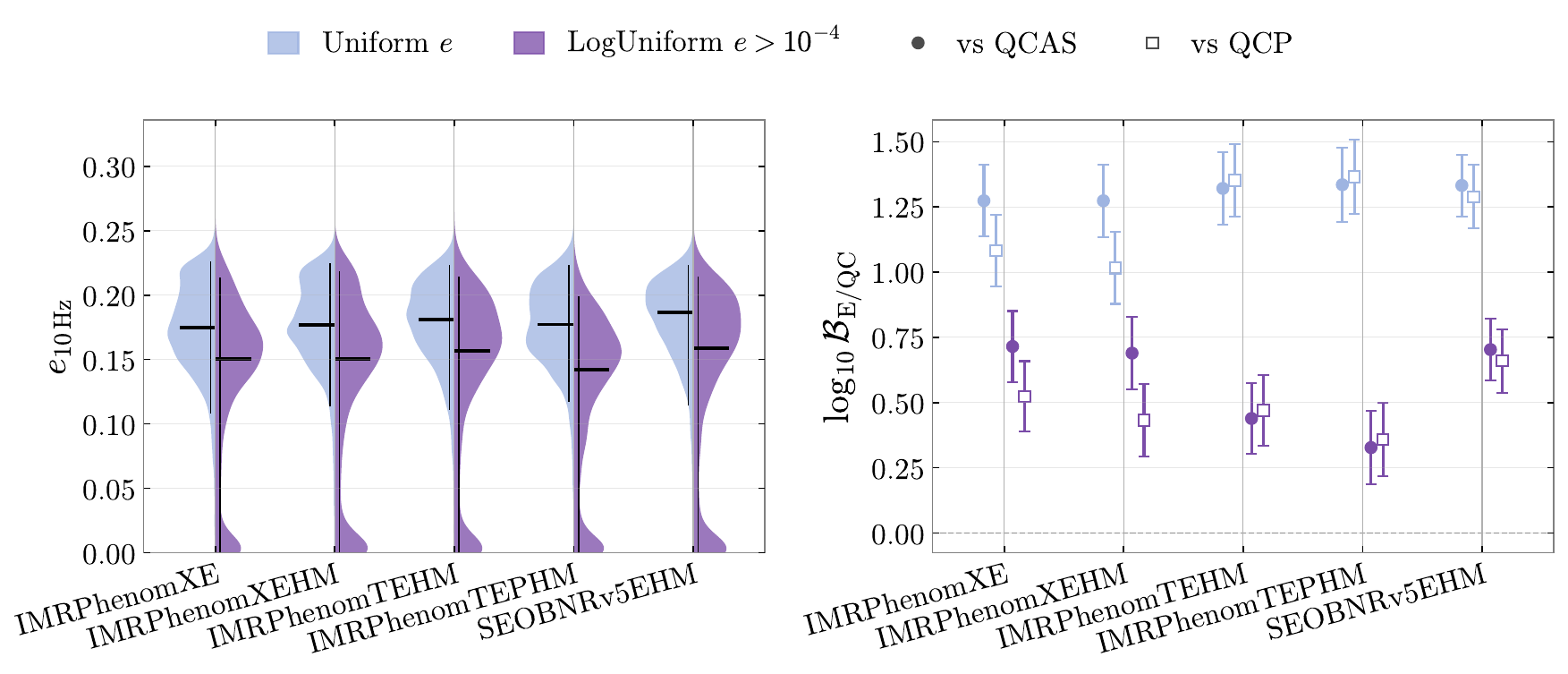}
    \caption{Comparison of posterior distributions obtained with a uniform eccentricity prior, $\eten\in[0,0.4]$ (blue), and a log-uniform one, $\eten\sim\mathrm{LogUniform}(10^{-4},0.4)$ (purple), for all the eccentric models. Left: $\eten$ posteriors, the eccentricity at $f_{\rm ref}=10$\,Hz in the definition of each model; horizontal black lines mark the medians and vertical lines the 90\% credible intervals. With the log-uniform prior all the posteriors keep their peak at $\eten\sim0.15$--$0.18$ and acquire a low-amplitude tail towards $\eten\to0$, which follows the prior. Right: $\log_{10}$ Bayes factors of each eccentric model against its QC aligned-spin (QCAS, filled circles) and precessing (QCP, open squares) counterpart. The Bayes factors decrease with the log-uniform prior but remain positive for all the models (\cref{tab:GW191204_171526_ecc_prior_all_models}).}
    \label{fig:ecclogu}
\end{figure}

\paragraph*{Eccentricity prior.}
With a log-uniform prior $\eten\sim\mathrm{LogUniform}(10^{-4}, 0.4)$, the posterior keeps its peak at $\eten\sim0.17$ and acquires a tail towards $e\to0$, $\eten = 0.15^{+0.06}_{-0.15}$ (\cref{fig:ecclogu}). The Bayes factors decrease to $\BXEXAS=0.72\pm0.10$ and $\BXEXP=0.52\pm0.10$. The direct Bayes factor between the two priors is $\log_{10}\mathcal{B}_{\rm LogUni/Uni}=-0.56\pm0.10$. This is the expected Occam penalty \cite{BayesFactorOccam}: the log-uniform prior places most of its mass at $e\lesssim 10^{-2}$, which the data disfavour. \Cref{tab:GW191204_171526_ecc_prior_all_models} shows that the same holds for all the eccentric models: with the log-uniform prior the eccentricity medians are $\eten = 0.14$--$0.16$, the Bayes factors remain positive against both the aligned-spin ($0.33$--$0.72$) and the precessing ($0.36$--$0.66$) QC baselines.

\begin{table*}[htbp]
\centering
\small
\setlength{\tabcolsep}{3pt}
\renewcommand{\arraystretch}{1.25}
\caption{Posterior medians and 90\% credible intervals for GW191204\_171526 obtained with the eccentric waveform models with a uniform eccentricity prior, $e \sim \mathrm{Uniform}(0, 0.4)$, and a log-uniform one, $e \sim \mathrm{LogUniform}(10^{-4}, 0.4)$, both at $f_{\rm ref} = 10$\,Hz. $e_{10\,\rm Hz}$ is the eccentricity at $f_{\rm ref}=10$\,Hz in the definition of each model, $\mathcal{M}$ the detector-frame chirp mass, $q=m_2/m_1\leq1$ the mass ratio, $\chi_{\rm eff}$ the effective inspiral spin, $\rho_{\rm mf}$ the network matched-filter SNR and $\log_{10}\mathcal{B}_{S/N}$ the signal-versus-noise Bayes factor. $\log_{10}\mathcal{B}_{\rm QCAS}$ and $\log_{10}\mathcal{B}_{\rm QCP}$ are the Bayes factors against the QC aligned-spin (QCAS) and precessing (QCP) models listed in the QCAS/QCP column: XAS/XP denotes \XAS{}/\XP{}, XHM/XPHM denotes IMRPhenomXHM/IMRPhenomXPHM, THM/TPHM denotes \THM{}/\TPHM{}, and v5HM/v5PHM denotes SEOBNRv5HM/SEOBNRv5PHM; and $\log_{10}\mathcal{B}_{\rm LogUni/Uni}$ the one between the two priors of the same model.}
\label{tab:GW191204_171526_ecc_prior_all_models}
\resizebox{\linewidth}{!}{%
\begin{tabular}{llcccccccccc}
\toprule
Model & Prior & $e_{10\,\rm Hz}$ & $\mathcal{M}\,[M_\odot]$ & $q$ & $\chi_{\rm eff}$ & $\rho_{\rm mf}$ & $\log_{10}\mathcal{B}_{S/N}$ & QCAS/QCP & $\log_{10}\mathcal{B}_{\rm QCAS}$ & $\log_{10}\mathcal{B}_{\rm QCP}$ & $\log_{10}\mathcal{B}_{\rm LogUni/Uni}$ \\
\midrule
\XE{} & Uniform & $0.18^{+0.05}_{-0.07}$ & $9.60^{+0.08}_{-0.08}$ & $0.62^{+0.30}_{-0.18}$ & $0.14^{+0.09}_{-0.06}$ & $17.2^{+0.1}_{-0.2}$ & $49.06$ & XAS/XP & $+1.27 \pm 0.10$ & $+1.08 \pm 0.10$ & -- \\
 & LogUni & $0.15^{+0.06}_{-0.15}$ & $9.63^{+0.09}_{-0.09}$ & $0.61^{+0.32}_{-0.19}$ & $0.15^{+0.09}_{-0.06}$ & $17.2^{+0.2}_{-0.3}$ & $48.50$ & XAS/XP & $+0.72 \pm 0.10$ & $+0.52 \pm 0.10$ & $-0.56 \pm 0.10$ \\
\midrule
\XEHM{} & Uniform & $0.18^{+0.05}_{-0.06}$ & $9.60^{+0.08}_{-0.08}$ & $0.64^{+0.30}_{-0.19}$ & $0.13^{+0.08}_{-0.06}$ & $17.2^{+0.2}_{-0.3}$ & $49.01$ & XHM/XPHM & $+1.27 \pm 0.10$ & $+1.02 \pm 0.10$ & -- \\
 & LogUni & $0.15^{+0.07}_{-0.15}$ & $9.64^{+0.09}_{-0.10}$ & $0.64^{+0.30}_{-0.19}$ & $0.14^{+0.08}_{-0.06}$ & $17.2^{+0.2}_{-0.3}$ & $48.43$ & XHM/XPHM & $+0.69 \pm 0.10$ & $+0.43 \pm 0.10$ & $-0.58 \pm 0.10$ \\
\midrule
\TEHM{} & Uniform & $0.18^{+0.04}_{-0.07}$ & $9.59^{+0.09}_{-0.07}$ & $0.65^{+0.29}_{-0.18}$ & $0.13^{+0.08}_{-0.05}$ & $17.2^{+0.1}_{-0.2}$ & $49.05$ & THM/TPHM & $+1.32 \pm 0.10$ & $+1.35 \pm 0.10$ & -- \\
 & LogUni & $0.16^{+0.06}_{-0.16}$ & $9.63^{+0.09}_{-0.09}$ & $0.68^{+0.27}_{-0.22}$ & $0.14^{+0.08}_{-0.05}$ & $17.1^{+0.2}_{-0.4}$ & $48.16$ & THM/TPHM & $+0.44 \pm 0.10$ & $+0.47 \pm 0.10$ & $-0.88 \pm 0.10$ \\
\midrule
\TEPHM & Uniform & $0.18^{+0.05}_{-0.06}$ & $9.60^{+0.08}_{-0.08}$ & $0.64^{+0.26}_{-0.18}$ & $0.13^{+0.07}_{-0.05}$ & $17.3^{+0.2}_{-0.3}$ & $49.06$ & THM/TPHM & $+1.34 \pm 0.10$ & $+1.37 \pm 0.10$ & -- \\
 & LogUni & $0.14^{+0.06}_{-0.14}$ & $9.65^{+0.08}_{-0.07}$ & $0.71^{+0.22}_{-0.26}$ & $0.13^{+0.10}_{-0.05}$ & $17.2^{+0.3}_{-0.4}$ & $48.05$ & THM/TPHM & $+0.33 \pm 0.10$ & $+0.36 \pm 0.10$ & $-1.01 \pm 0.11$ \\
\midrule
SEOBNRv5EHM & Uniform & $0.19^{+0.04}_{-0.07}$ & $9.60^{+0.09}_{-0.07}$ & $0.71^{+0.24}_{-0.23}$ & $0.12^{+0.08}_{-0.05}$ & $17.2^{+0.1}_{-0.3}$ & $49.14$ & v5HM/v5PHM & $+1.33 \pm 0.08$ & $+1.29 \pm 0.09$ & -- \\
 & LogUni & $0.16^{+0.06}_{-0.16}$ & $9.63^{+0.09}_{-0.09}$ & $0.73^{+0.23}_{-0.27}$ & $0.13^{+0.09}_{-0.05}$ & $17.2^{+0.2}_{-0.4}$ & $48.51$ & v5HM/v5PHM & $+0.70 \pm 0.08$ & $+0.66 \pm 0.09$ & $-0.63 \pm 0.09$ \\
\bottomrule
\end{tabular}}
\end{table*}
\paragraph*{Chirp-mass prior bounds.}
The default chirp-mass prior is $\mathcal{M}\in[9.5, 9.9]\,M_\odot$, and the lower 5\% quantile of the \XE{} chirp mass lies close to its lower edge ($9.52\,M_\odot$). Since a posterior railing against a prior bound could bias the evidence of one model with respect to the other, we repeat the \XE{}, \XAS{} and \XP{} analyses with $\mathcal{M}\in[8, 9.9]\,M_\odot$. The \XE{} posterior extends only slightly below the former bound, $\mathcal{M} = 9.59^{+0.09}_{-0.10}\,M_\odot$, yielding $\BXEXAS = 1.24\pm0.10$, against $1.27\pm0.10$ with the default prior, and $\eten = 0.18^{+0.05}_{-0.07}$, identical to the default result. Therefore, this little railing does not seem to affect our results.

\paragraph*{Eccentricity evolution test.}
\label{sm:eect}

\begin{figure}[h]
    \centering
    \includegraphics[width=0.35\columnwidth]{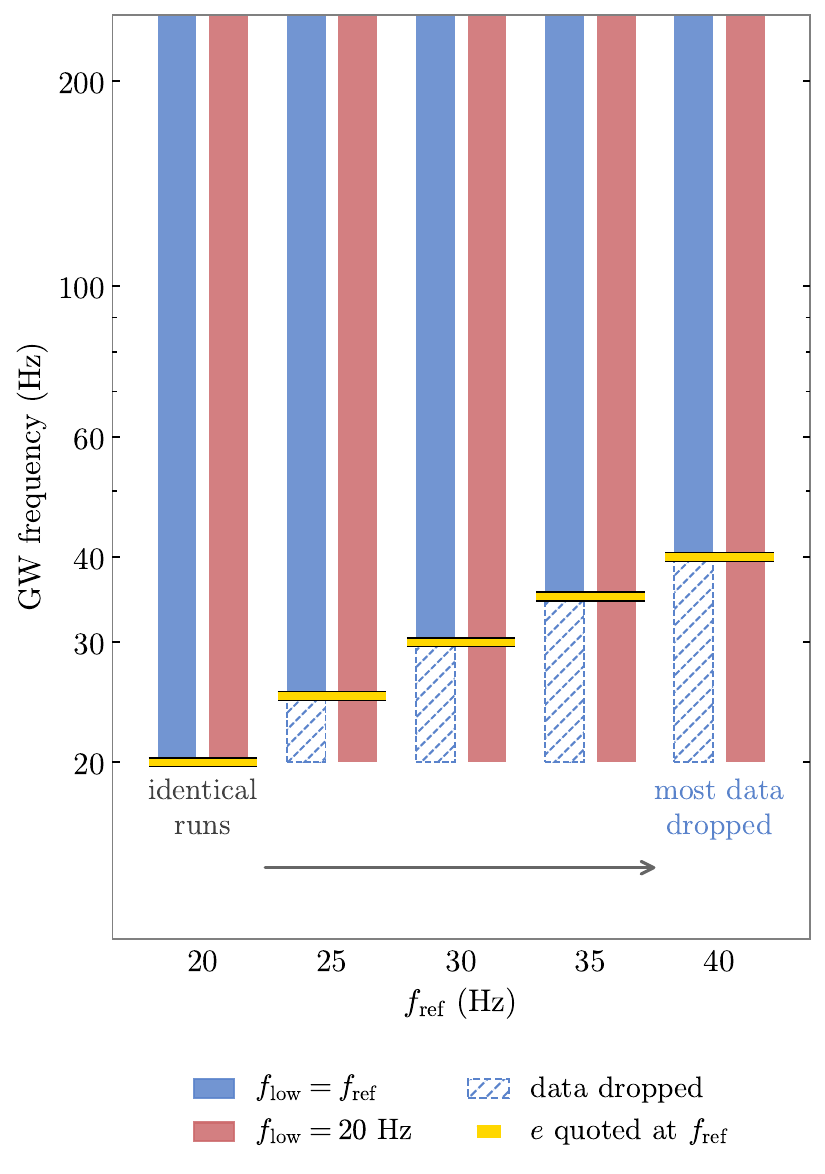}\hspace{0.02\columnwidth}%
    \includegraphics[width=0.45\columnwidth]{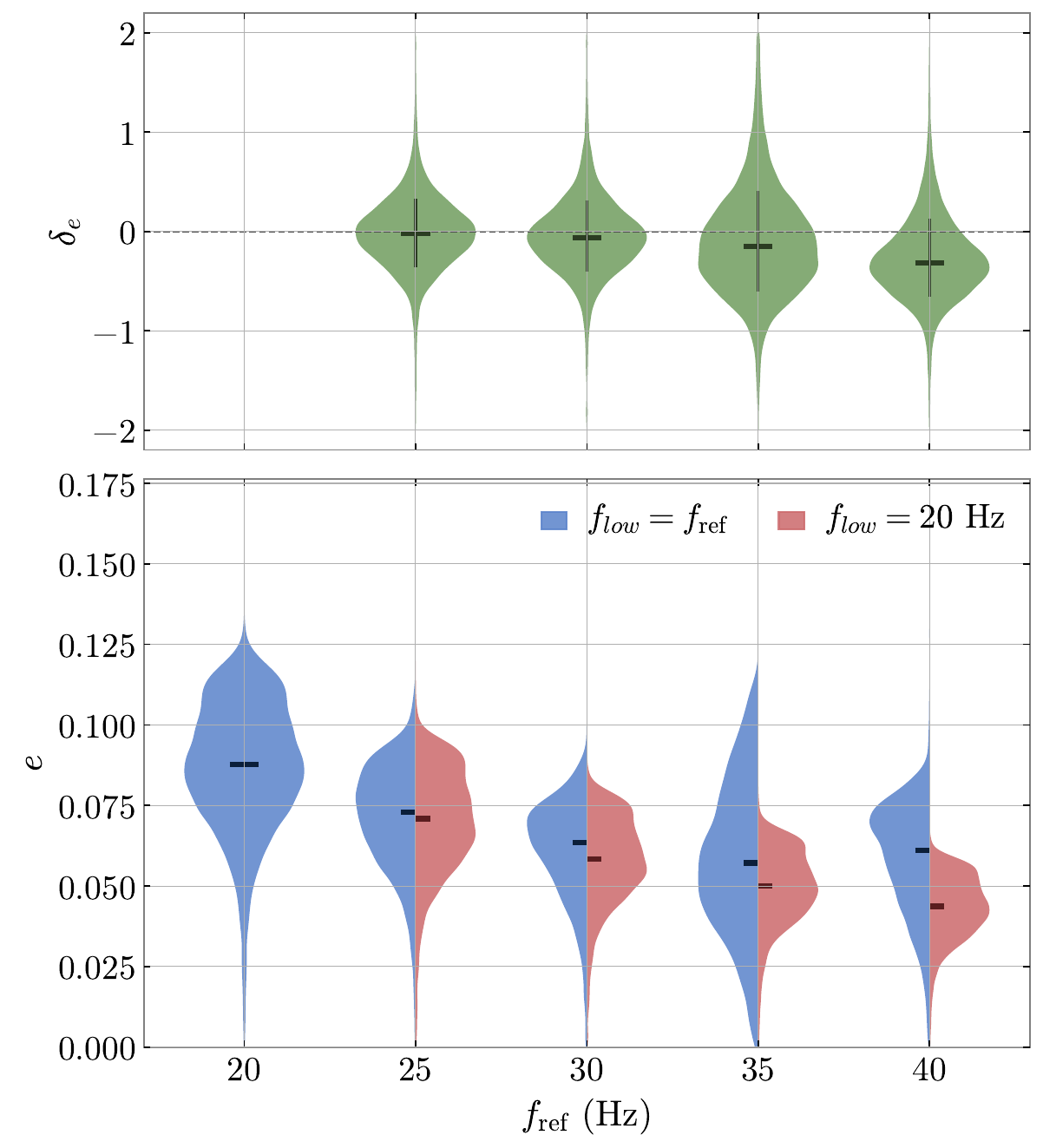}
    \caption{Eccentricity evolution consistency test. Left: analyses compared. For each $f_{\rm ref}$, the red bar is the analysis whose likelihood starts at $f_{\rm low}=20$\,Hz, in which \XE{} evolves the eccentricity to $f_{\rm ref}$ ($e_{\rm GR}$), and the blue bar the analysis whose likelihood starts at $f_{\rm low}=f_{\rm ref}$, which measures it only from the data above $f_{\rm ref}$ ($e_{\rm obs}$); the hatched region marks the data that the latter does not use. Yellow bars mark the frequency at which the eccentricity is quoted. At $f_{\rm ref}=20$\,Hz both analyses coincide. Right, top: $\delta_e$ between the eccentricity measured at different reference frequencies (red) and the one measured by analyses whose likelihood starting frequency ($f_{\rm low}$) starts at $f_{\rm ref}$ (blue). The line marks the 68\% interval. All waveforms are generated from $f_{\rm min}=10$\,Hz. Right, bottom: eccentricity posteriors measured at $f_{\rm ref}$ (red) and likelihood starting frequency ($f_{\rm low}=f_{\rm ref}$) (blue).}
    \label{fig:eect}
\end{figure}

We perform a similar analysis as Ref.~\cite{Bhat_2025} to check whether the eccentricity evolution in the data is consistent with general relativity (GR). We do so by comparing the eccentricity measured at different reference frequencies $f_{\rm ref}\in\{25, 30, 35, 40\}$\,Hz and using two different analyses (left panel of \cref{fig:eect}). In the first, the likelihood is always integrated from 20\,Hz despite the eccentricity being quoted at different $f_{\rm ref}$. We call it $e_{\rm GR}(f_{\rm ref})$, since we use the same data for each $f_{\rm ref}$ and hence, the eccentricities at different frequencies can only originate from the dynamics implemented in the \XE{} model that follow radiation-reaction eccentricity evolution predicted by GR (for more details on the dynamics we refer to Ref. \cite{IMRPhenomXE}). Unlike Ref.~\cite{Bhat_2025}, here we perform a new PE run for each $f_{\rm ref}$, while they obtain $e_{\rm GR}$ by evolving the low-frequency posterior samples with a 3PN expression and reweighting them to the prior of $e_{\rm obs}$. Our method requires no reweighting, since all analyses place the same prior on $e(f_{\rm ref})$. In the second, the likelihood is integrated starting from $f_{\rm ref}$ ($f_{\rm low}=f_{\rm ref}$), which can potentially reduce biases if noise below $f_{\rm ref}$ mimics eccentricity. We call this $e_{\rm obs}(f_{\rm ref})$, since as we increase the reference frequency, the data used in the analysis is progressively reduced. Both analyses generate the waveform from $f_{\rm min}=10$\,Hz and use the same priors. We then compute the fractional difference $\delta_e$:

\begin{equation}
    \delta_e (f_{\rm ref}) = 2 \, \frac{e_{\rm GR}(f_{\rm ref})-e_{\rm obs}(f_{\rm ref})}{e_{\rm GR}(f_{\rm ref})+e_{\rm obs}(f_{\rm ref})}.
\end{equation}

At $f_{\rm ref}=20$\,Hz the two analyses coincide, so $\delta_e$ is trivially zero. At the other $f_{\rm ref}$, if the eccentricity in the data evolves as predicted by the dynamics of the model (based on GR), $\delta_e$ should be consistent with zero. Computing $\delta_e$ requires a one-to-one map between the samples of the $e_{\rm GR}$ and $e_{\rm obs}$ posteriors ($N_{\rm GR}, N_{\rm obs}\sim10^{4}$ samples each). Since they come from independent runs, there is no natural pairing between their samples, and the posterior of $\delta_e$ follows from the product of the two posteriors. We therefore establish the map with a random permutation: we first draw $n=\min(N_{\rm GR},N_{\rm obs})$ samples without replacement from each posterior, which we relabel $\{e_{\rm GR}^{(i)}\}_{i=1}^{n}$ and $\{e_{\rm obs}^{(i)}\}_{i=1}^{n}$. Then, to reduce any potential bias coming from a single pairing, we use 200 random permutations $\pi_{j}$ of $\{1,\dots,n\}$ ($j=1,\dots,200$) and evaluate
\begin{equation}
    \delta_e^{(i,j)}(f_{\rm ref}) = 2\,\frac{e_{\rm GR}^{(i)}-e_{\rm obs}^{(\pi_j(i))}}{e_{\rm GR}^{(i)}+e_{\rm obs}^{(\pi_j(i))}}, \qquad i=1,\dots,n .
\end{equation}

The $n \times 200$ values $\delta_e^{(i, j)}$ are the samples of the $\delta_e$ posterior. We quote the median and the 68\% interval (16th--84th percentiles) and consider the test passed at a given $f_{\rm ref}$ when this interval contains $\delta_e=0$. We obtain $\delta_e = -0.02^{+0.34}_{-0.33}$, $-0.06^{+0.36}_{-0.33}$, $-0.15^{+0.58}_{-0.39}$ and $-0.31^{+0.64}_{-0.11}$ at 25, 30, 35 and 40\,Hz (\cref{fig:eect}). Therefore, the test is passed at every reference frequency: the eccentricity measured only from the high-frequency part of the signal agrees with the one that the GR dynamics of \XE{} predicts from the data above 20\,Hz, as expected if the eccentricity is a property of the source rather than an artefact of the low-frequency data.

\section{Injections}\label{sm:injections}
To assess the accuracy of \XE{} in a region as close to the event's maxL parameters as possible, we inject NR simulations from the SXS catalog~\cite{SXS2025}, which covers the region of the event sparsely. No simulation is consistent with the event's posteriors in mass ratio, spins and eccentricity at once, and at the event's mass none reaches 10\,Hz with $e_{\rm gw} \sim 0.18$. We therefore choose to inject two simulations. For the event's parameters we use the \XEHM{} rather than the \XE{} analysis: \XEHM{} extends \XE{} with the higher modes, which, like the injected NR waveforms, carry information on the orientation of the binary, so in principle it measures the inclination and the other extrinsic parameters more accurately. First, the QC simulation SXS:BBH:1412 (catalog eccentricity $5\times10^{-4}$), with $q = 0.61$, $\chi_{1z} = 0.40$ and $\chi_{2z} = -0.30$ ($\chi_{\rm eff} = 0.13$), close to the event's \XEHM{} maxL values ($q = 0.47$, $\chi_{\rm eff} = 0.17$). Scaled to the median detector-frame total mass of the event's \XEHM{} posterior, $M_{\rm tot} = 22.7\,M_\odot$, its 145 orbits start at 14\,Hz, 12.9\,s before the peak, and it spends 5.2\,s ($\sim 80$ orbits) above 20\,Hz. Second, the eccentric, non-spinning simulation SXS:BBH:2530 with $q = 0.5$ and 25.7 orbits. We measure its eccentricity with \textsc{gw\_eccentricity}~\cite{RamosBuades2022,Shaikh_2023,Shaikh_2025} at the orbit-averaged frequency of the (2,2) mode, the convention for $f_{\rm ref}$ in our models: scaled to $M_{\rm tot} = 86.5\,M_\odot$, $e_{\rm gw} = 0.15$ at 10\,Hz and $0.075$ at 20\,Hz. At the event's mass, the simulation would start above 30\,Hz; at $86.5\,M_\odot$ it starts at 10\,Hz but spends only 0.4\,s ($\sim 6$ orbits) above 20\,Hz, so it tests \XE{} on an eccentric signal dominated by the late inspiral and merger rather than on one as long as the event.

Both SXS waveforms include all modes up to $\ell = 8$ of the $N = 2$ extrapolation, loaded with the \texttt{sxs} package~\cite{sxs_package}. SXS:BBH:1412 and SXS:BBH:2530 are injected with the extrinsic parameters of the event's \XEHM{} maxL sample ($\theta_{JN} = 2.86$ rad, so the higher modes are weak), at $d_L = 706.5$ and $1838.1$\,Mpc respectively, which give a network optimal SNR of 17.1 with the event's H1 and L1 PSDs. Each is injected into zero noise and into real data at $-64$, $+128$ and $+256$\,s from the event, avoiding the data segment where the event is, the H1 glitch at $-9.5$\,s and glitches in L1. None of the three analysis segments contains a glitched identified in the \textsc{pycWB}~\cite{pycWB} of the significance study of \cref{sm:significance}. All injections are analysed with the settings of the event described in Sec.~\hyperref[sec:event_analysis]{Event and analysis}, except that \texttt{maxmcmc}$=100000$, the calibration uncertainty is not marginalised and the chirp-mass prior is widened to $[5, 100]\,M_\odot$. For these injections, the sampler needs $\sim 10^4$ -- $10^5$ steps per new live point to reach its target of $60$ accepted steps, so a limit of \texttt{maxmcmc}$=5000$ would cut the walks short. The results are summarized in \Cref{tab:nr_injections}.

Neither simulation leads to a preference for \XE{} at the event's SNR, and in both cases \XE{} recovers the injected parameters as well as the QC model does (\cref{tab:nr_injections}). For the QC simulation SXS:BBH:1412, \XE{} finds no eccentricity: $\BXEXAS<0$ in every realisation and the eccentricity posteriors extend down to $\eten\simeq0$, whereas the event's posterior excludes zero. The other injected parameters are recovered except $\mathcal{M}$ in one real-noise stretch, which \XAS{} also misses. For the eccentric SXS:BBH:2530, the injected eccentricity lies within the \XE{} 90\% credible interval (CI) in every realisation; the few parameters that fall outside in real noise are missed by \XAS{} as well, so these offsets come from the noise rather than from the eccentric part of \XE{}. Its Bayes factors are higher than those of SXS:BBH:1412 but still negative, i.e.\ at this SNR the eccentric signal is recovered correctly but cannot be distinguished from a QC one. The next test shows that this is set by the SNR.

\begin{table*}[htbp]
\centering
\small
\setlength{\tabcolsep}{4pt}
\renewcommand{\arraystretch}{1.25}
\colorlet{recov}{ForestGreen!18}
\colorlet{norecov}{BrickRed!22}
\newcommand{\ok}{\cellcolor{recov}}
\newcommand{\no}{\cellcolor{norecov}}
\caption{NR injections mimicking \event{} (network SNR 17.1, event PSDs and \XEHM{} maxL extrinsic parameters), in zero noise and in real noise at the geocentric time of the event. $\log_{10}\mathcal{B}$ of \XE{} against \XAS{} and of IMRPhenomXEHM against IMRPhenomXHM, with the nested-sampling errors added in quadrature, and \XE{} medians and 90\% credible intervals. Green (red) cells mark posteriors whose 90\% credible interval contains (excludes) the injected value. The bottom rows give the difference between the Bayes factors of the eccentric and the QC simulation in zero noise and averaged over the three real-noise realisations (the two differ in mass and spins, so this only indicates the size of the effect). The injected eccentricity of SXS:BBH:2530 is $e_{\rm gw} = 0.15$ at 10\,Hz, measured with \textsc{gw\_eccentricity}~\cite{RamosBuades2022,Shaikh_2023,Shaikh_2025} at the orbit-averaged frequency of the (2,2) mode; SXS:BBH:1412 is QC (catalog eccentricity $5\times10^{-4}$). $\mathcal{M}$ is the detector-frame chirp mass, $\eten$ the \XE{} eccentricity at $f_{\rm ref}=10$\,Hz, $q=m_2/m_1\leq1$ the mass ratio and $\chi_{\rm eff}$ the effective-spin parameter.}

\label{tab:nr_injections}
\begin{tabular}{llcccccc}
\toprule
 & & $\BXEXAS$ & $\log_{10}\mathcal{B}_{\rm XEHM/XHM}$ & $\eten$ & $\mathcal{M}\,[M_\odot]$ & $q$ & $\chi_{\rm eff}$ \\
\midrule
SXS:BBH:1412 & Injected & -- & -- & $\simeq 0$ & $9.54$ & $0.61$ & $0.13$ \\
$M = 22.7\,M_\odot$ & Zero noise & $-0.57 \pm 0.11$ & $-0.48 \pm 0.11$ & \ok$0.05^{+0.09}_{-0.05}$ & \ok$9.53^{+0.06}_{-0.07}$ & \ok$0.64^{+0.31}_{-0.31}$ & \ok$0.15^{+0.15}_{-0.07}$ \\
 & Real, $-64$\,s & $-0.29 \pm 0.11$ & $-0.34 \pm 0.11$ & \ok$0.08^{+0.11}_{-0.08}$ & \no$9.42^{+0.08}_{-0.09}$ & \ok$0.72^{+0.25}_{-0.28}$ & \ok$0.08^{+0.11}_{-0.06}$ \\
 & Real, $+128$\,s & $-0.33 \pm 0.11$ & $-0.34 \pm 0.11$ & \ok$0.08^{+0.10}_{-0.07}$ & \ok$9.56^{+0.07}_{-0.08}$ & \ok$0.69^{+0.27}_{-0.25}$ & \ok$0.17^{+0.10}_{-0.06}$ \\
 & Real, $+256$\,s & $-0.48 \pm 0.11$ & $-0.50 \pm 0.11$ & \ok$0.06^{+0.13}_{-0.05}$ & \ok$9.52^{+0.10}_{-0.08}$ & \ok$0.65^{+0.31}_{-0.45}$ & \ok$0.14^{+0.30}_{-0.07}$ \\
\midrule
SXS:BBH:2530 & Injected & -- & -- & $0.15$ & $35.1$ & $0.50$ & $0.00$ \\
$M = 86.5\,M_\odot$ & Zero noise & $-0.24 \pm 0.09$ & $-0.33 \pm 0.09$ & \ok$0.10^{+0.14}_{-0.09}$ & \ok$38.2^{+4.3}_{-3.9}$ & \ok$0.68^{+0.28}_{-0.25}$ & \ok$0.08^{+0.17}_{-0.16}$ \\
 & Real, $-64$\,s & $-0.18 \pm 0.09$ & $-0.14 \pm 0.09$ & \ok$0.12^{+0.15}_{-0.11}$ & \ok$37.2^{+4.0}_{-3.5}$ & \ok$0.68^{+0.27}_{-0.22}$ & \ok$0.06^{+0.16}_{-0.16}$ \\
 & Real, $+128$\,s & $-0.05 \pm 0.09$ & $-0.09 \pm 0.09$ & \ok$0.17^{+0.14}_{-0.15}$ & \ok$33.6^{+3.7}_{-3.5}$ & \ok$0.64^{+0.30}_{-0.23}$ & \no$-0.22^{+0.19}_{-0.19}$ \\
 & Real, $+256$\,s & $-0.48 \pm 0.09$ & $-0.50 \pm 0.09$ & \ok$0.08^{+0.14}_{-0.07}$ & \no$40.5^{+4.6}_{-4.0}$ & \no$0.77^{+0.20}_{-0.26}$ & \ok$0.14^{+0.16}_{-0.17}$ \\
\midrule
$\Delta\log_{10}\mathcal{B}$ & Zero noise & $+0.33 \pm 0.14$ & $+0.15 \pm 0.14$ & & & & \\
(2530 $-$ 1412) & Real, average & $+0.13 \pm 0.08$ & $+0.15 \pm 0.08$ & & & & \\
\bottomrule
\end{tabular}
\end{table*}
 
To find out whether the negative Bayes factors of the SXS:BBH:2530 zero-noise injection reflect a limitation of the models or of the SNR, we repeat it with the A+ design-sensitivity PSD~\cite{T2000012} (\cref{tab:nr_injections_psd}). At the event's SNR, changing the PSD raises the Bayes factors of all the eccentric models only slightly, and they remain negative. At the same distance, where the A+ PSD gives almost three times the SNR ($\rho_{\rm opt}=48.3$), all the eccentric models are strongly favoured ($\log_{10}\mathcal{B}\approx8$) and \XE{} recovers the injected eccentricity, chirp mass and mass ratio. Hence, the SNR, and not the waveform models, is what prevents a confident eccentricity measurement for a signal like SXS:BBH:2530: at the SNR of \event{} its eccentricity is only marginally distinguishable from zero, and in real noise some parameters can be shifted (\cref{tab:nr_injections}), while at higher SNR the eccentric models recover it correctly.

\begin{table*}[htbp]
\centering
\small
\setlength{\tabcolsep}{3pt}
\renewcommand{\arraystretch}{1.25}
\colorlet{recov}{ForestGreen!18}
\colorlet{norecov}{BrickRed!22}
\providecommand{\ok}{\cellcolor{recov}}
\providecommand{\no}{\cellcolor{norecov}}
\caption{SXS:BBH:2530 zero-noise injection (the zero-noise injection of \cref{tab:nr_injections}, $M = 86.5\,M_\odot$, \XEHM{} maxL extrinsic parameters of \event{}) analysed with the event's PSDs and with A+ design PSDs, at the event's network SNR and at the event's distance. $\rho_{\rm opt}$ is the network optimal SNR of the injected signal. $\log_{10}\mathcal{B}$ of \XE{} against \XAS{}, of \XEHM{} against IMRPhenomXHM and of \TEHM{} against IMRPhenomXHM, with the nested-sampling errors added in quadrature. \TEHM{} is compared with IMRPhenomXHM because no \THM{} analysis of these injections was performed; on \event{} the two QC models give evidences that agree to $0.02 \pm 0.10$ in $\log_{10}$. $\Delta\ln\mathcal{L}_{\max}$ is the difference between the largest distance- and time-marginalised log-likelihoods of the \XE{} and \XAS{} posterior samples. \XE{} medians and 90\% credible intervals; the injected eccentricity is $e_{\rm gw}$ at 10\,Hz~\cite{RamosBuades2022,Shaikh_2023,Shaikh_2025}. $\mathcal{M}$ is the detector-frame chirp mass, $q=m_2/m_1\leq1$ the mass ratio and $\chi_{\rm eff}$ the effective inspiral spin. Green (red) cells mark posteriors whose 90\% credible interval contains (excludes) the injected value.}
\label{tab:nr_injections_psd}
\begin{tabular}{lcccccccccc}
\toprule
PSD & $d_L$\,[Mpc] & $\rho_{\rm opt}$ & \shortstack{$\log_{10}\mathcal{B}$\\XE/XAS} & \shortstack{$\log_{10}\mathcal{B}$\\XEHM/XHM} & \shortstack{$\log_{10}\mathcal{B}$\\TEHM/XHM} & $\Delta\ln\mathcal{L}_{\max}$ & $\eten$ & $\mathcal{M}\,[M_\odot]$ & $q$ & $\chi_{\rm eff}$ \\
\midrule
Injected & -- & -- & -- & -- & -- & -- & $0.15$ & $35.1$ & $0.50$ & $0.00$ \\
Event & $1838$ & $17.1$ & $-0.24 \pm 0.09$ & $-0.33 \pm 0.09$ & $-0.45 \pm 0.09$ & $+0.8$ & \ok$0.10^{+0.14}_{-0.09}$ & \ok$38.2^{+4.3}_{-3.9}$ & \ok$0.68^{+0.28}_{-0.25}$ & \ok$0.08^{+0.17}_{-0.16}$ \\
A+ & $5189$ & $17.1$ & $-0.13 \pm 0.09$ & $-0.16 \pm 0.09$ & $-0.14 \pm 0.09$ & $+2.4$ & \ok$0.11^{+0.10}_{-0.10}$ & \ok$36.1^{+2.6}_{-2.4}$ & \ok$0.59^{+0.33}_{-0.18}$ & \ok$0.01^{+0.14}_{-0.13}$ \\
A+ & $1838$ & $48.3$ & $+7.70 \pm 0.11$ & $+8.01 \pm 0.12$ & $+7.93 \pm 0.12$ & $+23.4$ & \ok$0.15^{+0.03}_{-0.03}$ & \ok$35.2^{+0.9}_{-0.8}$ & \ok$0.51^{+0.08}_{-0.06}$ & \ok$-0.01^{+0.05}_{-0.05}$ \\
\bottomrule
\end{tabular}
\end{table*}
 
\paragraph*{Model injections.}
Model injections allow us to further test the accuracy of \XE{} for parameter estimation close to the real event's parameters with longer signals, as well as its ability to distinguish eccentric from QC signals. They also help us to better understand which part of the observed Bayes factor can be attributed to the signal and which to the noise. To determine which Bayes factor is produced by an eccentric signal like the event's at its SNR, we inject with two waveforms, \TEHM{} and SEOBNRv5EHM using the maxL parameters of the IMRPhenomTEHM run on the data. These are $m_1=15.7\,M_\odot$, $m_2=7.9\,M_\odot$, $\chi_{1z}=0.25$, $\chi_{2z}=-0.02$, $\eten=0.186$, $d_L=679$\,Mpc and $\theta_{JN}=0.46$ rad, giving an optimal network SNR $\rho_{\rm opt}=17.3$ close to the event's matched-filter SNR. The optimal network SNR is computed as 

\begin{equation}
    \rho_{\rm opt}^2=\sum_{\rm det}\langle h_{\rm det}|h_{\rm det}\rangle_{\rm det}, \quad
    \langle h|g\rangle_{\rm det} = 4\,{\rm Re}\int_{f_{\rm low}}^{f_{\rm max}} \frac{\tilde h(f)\, \tilde g^*(f)}{S_{n,{\rm det}}(f)}\,df,
\end{equation}

where $h_{\rm det}$ is the signal projected onto each detector, $S_{n,{\rm det}}$ is the event's PSD in that detector, and $f_{\rm low}$, $f_{\rm max}$ are the frequency limits used in the event analysis (20\,Hz and 1792\,Hz, respectively).

We also inject the maxL \XE{} template ($\eten=0.216$, $d_L=638$\,Mpc). Each injection is placed in zero noise, in Gaussian noise (coloured by the event's PSDs), and in real noise 64\,s after the event. As QC controls, we inject the maxL IMRPhenomTHM and IMRPhenomTPHM templates ($\rho_{\rm opt}\sim 14.9$ and $15.0$) in the same noise configurations, with three Gaussian noise realisations each. The lower optimal SNR is due to the fact that the QC maxL matched-filter SNR is also smaller (due to a worse match with the data).

\begin{figure}[h]
    \centering
    \includegraphics[width=\textwidth]{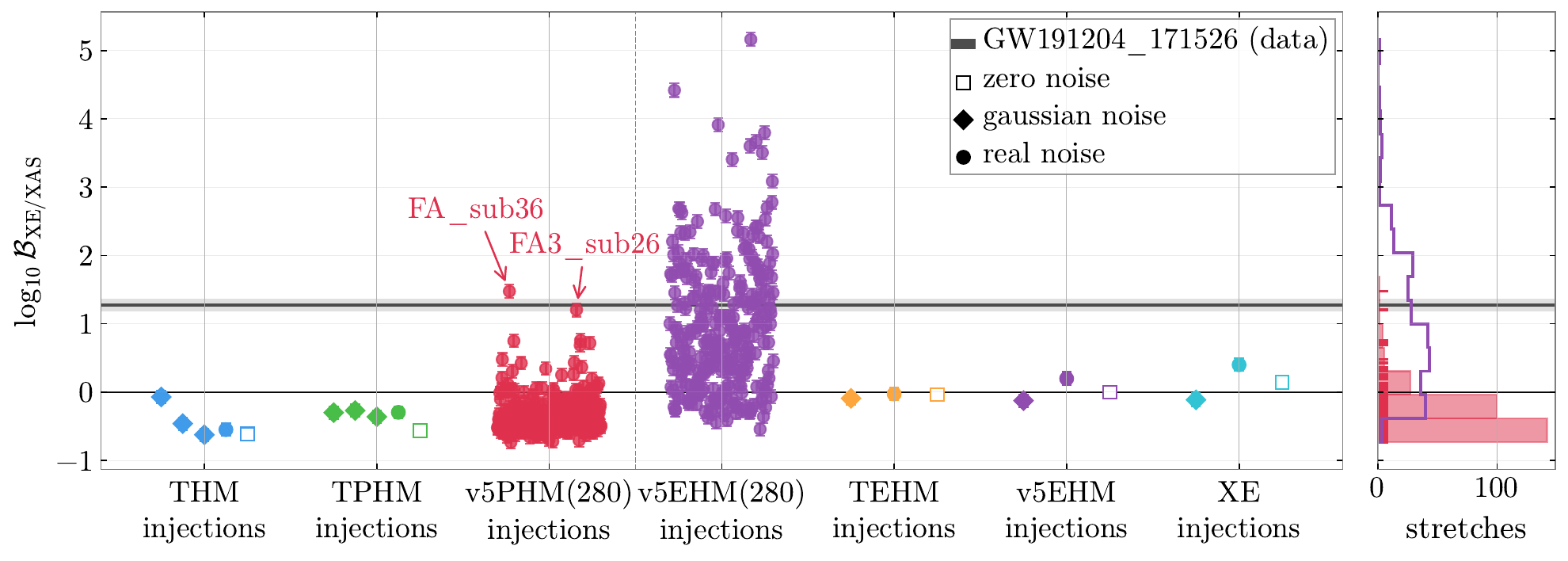}
    \caption{$\BXEXAS$ of every injection: First QC model injections, \THM{} (THM) and \TPHM{} (TPHM), in zero (open squares), Gaussian (diamonds) and real (circles) noise, followed by the 280 SEOBNRv5PHM real-noise realizations of the significance study. Next, the eccentric injections, including the 280 SEOBNRv5EHM real-noise realizations followed by the \TEHM{} (TEHM), SEOBNRv5EHM (TEHM's max-L params), \XE{} (XE) in zero, Gaussian and real noise. The horizontal band is the value on the data. Right: histograms of the two real-noise populations (see \cref{fig:false_alarm}). FA\_sub36 and FA3\_sub26 are the two QC injections that reach the data's Bayes factor (within statistical uncertainties), which we study in further detail in \cref{sm:outliers}}.
    \label{fig:false_alarm_all}
\end{figure}

Finally, we inject the same IMRPhenomTEHM template at higher SNR ($\rho_{\rm opt}=70$).  The optimal SNR is the SNR that a perfectly matching template recovers in the absence of noise; in noisy data the matched-filter SNR fluctuates around it by $\sim1$. Since $h\propto 1/d_L$, $\rho_{\rm opt}\propto 1/d_L$: keeping all other parameters fixed, we reduce the distance to $d_L = 679\,{\rm Mpc}\times 17.3/70 \simeq 168$\,Mpc, which gives $\rho_{\rm opt}=70$. The results are shown in \cref{fig:false_alarm_all}, where we also include the injections of the significance study (\cref{sm:significance}).

\Cref{tab:model_injections} lists the Bayes factors and \XE{} posteriors of the model injections, which show three things. First, at the event's SNR an eccentric signal like the one inferred for \event{} produces at most a mild preference for \XE{}: none of the eccentric injections reaches the observed $\BXEXAS=1.27$, and most give values compatible with zero. Eccentricity posteriors' 90\% CIs contain the injected values in all cases except the real-noise \XE{} injection, but the posteriors are broad and extend to $\eten\sim0$. Second, the QC injections give systematically lower Bayes factors, so an eccentric signal at this SNR shifts $\BXEXAS$ upwards by $\sim0.5$ even when it does not make it positive. Third, at $\rho_{\rm opt}=70$ the same eccentric signal is unambiguous ($\BXEXAS\sim16$--$17.5$) and the eccentricity is measured to $\sim0.01$; the posteriors are then narrower than the shifts produced by the noise realisation and by the differences between \TEHM{} and \XE{}, so the injected value is recovered in zero noise but lies just outside the posteriors in Gaussian and real noise. Together, these results indicate that an eccentric signal alone does not explain the observed $\BXEXAS=1.27$ at this SNR: it also requires a favourable noise fluctuation, which, as \cref{sm:significance} shows, real noise produces far more often for eccentric than for QC signals.

\begin{table*}[htbp]
\centering
\small
\setlength{\tabcolsep}{4pt}
\renewcommand{\arraystretch}{1.25}
\colorlet{recov}{ForestGreen!18}
\colorlet{norecov}{BrickRed!22}
\newcommand{\ok}{\cellcolor{recov}}
\newcommand{\no}{\cellcolor{norecov}}
\caption{Model injections mimicking \event{} (event PSDs), in zero noise, in Gaussian noise and in real noise close to the geocentric time of the event. The injected waveform is given in the first column; the injected parameters are the maxL sample of the event's run of the model in the same cell (for SEOBNRv5EHM, the one of IMRPhenomTEHM), with the luminosity distance adapted to the target network matched-filter SNR, $\rho_{\rm mf}$. $\log_{10}\mathcal{B}$ of \XE{} against \XAS{} ($\log_{10}\mathcal{B}_{\rm XE/XAS}$) and against \XP{} ($\log_{10}\mathcal{B}_{\rm XE/XP}$), with the nested-sampling errors added in quadrature, $\rho_{\rm mf}$ and the \XE{} medians and 90\% credible intervals. The injected $\rho_{\rm mf}$ is the matched-filter SNR of the maxL \XE{} sample in zero noise. Green (red) cells mark posteriors whose 90\% credible interval contains (excludes) the injected value; for the QC injections ($e=0$, at the edge of the prior) the eccentricity is marked green when $0$ is below its 95th percentile. The last row is \event{} itself (10\,Hz runs). $\mathcal{M}$ is the detector-frame chirp mass, $\eten$ the \XE{} eccentricity at $f_{\rm ref}=10$\,Hz, $q=m_2/m_1\leq1$ the mass ratio and $\chi_{\rm eff}$ the effective inspiral spin.}

\label{tab:model_injections}
\begin{tabular}{llccccccc}
\toprule
 & & $\BXEXAS$ & $\log_{10}\mathcal{B}_{\rm XE/XP}$ & $\rho_{\rm mf}$ & $\eten$ & $\mathcal{M}\,[M_\odot]$ & $q$ & $\chi_{\rm eff}$ \\
\midrule
\texttt{IMRPhenomTHM} & Injected & -- & -- & $14.8$ & $\simeq 0$ & $9.70$ & $0.46$ & $0.25$ \\
THM maxL & Zero noise & $-0.62 \pm 0.09$ & $-0.22 \pm 0.09$ & $14.7^{+0.1}_{-0.2}$ & \ok$0.06^{+0.10}_{-0.05}$ & \ok$9.67^{+0.08}_{-0.08}$ & \ok$0.57^{+0.37}_{-0.31}$ & \ok$0.18^{+0.19}_{-0.08}$ \\
 & Gaussian & $-0.07 \pm 0.09$ & $+0.32 \pm 0.09$ & $16.3^{+0.2}_{-0.3}$ & \ok$0.15^{+0.12}_{-0.13}$ & \ok$9.70^{+0.11}_{-0.12}$ & \ok$0.35^{+0.49}_{-0.10}$ & \ok$0.30^{+0.11}_{-0.18}$ \\
 & Gaussian 2 & $-0.46 \pm 0.09$ & $-0.12 \pm 0.09$ & $17.2^{+0.1}_{-0.2}$ & \ok$0.06^{+0.12}_{-0.06}$ & \ok$9.72^{+0.09}_{-0.09}$ & \ok$0.36^{+0.48}_{-0.18}$ & \ok$0.29^{+0.19}_{-0.16}$ \\
 & Gaussian 3 & $-0.62 \pm 0.09$ & $-0.54 \pm 0.09$ & $15.0^{+0.1}_{-0.2}$ & \ok$0.06^{+0.10}_{-0.05}$ & \ok$9.68^{+0.06}_{-0.07}$ & \ok$0.61^{+0.32}_{-0.27}$ & \ok$0.18^{+0.13}_{-0.07}$ \\
 & Real, $+64$\,s & $-0.55 \pm 0.09$ & $-0.52 \pm 0.09$ & $15.7^{+0.1}_{-0.2}$ & \ok$0.05^{+0.12}_{-0.05}$ & \ok$9.73^{+0.07}_{-0.07}$ & \ok$0.55^{+0.39}_{-0.27}$ & \ok$0.22^{+0.15}_{-0.09}$ \\
\midrule
\texttt{IMRPhenomTPHM} & Injected & -- & -- & $14.8$ & $\simeq 0$ & $9.59$ & $0.59$ & $0.11$ \\
TPHM maxL & Zero noise & $-0.56 \pm 0.09$ & $-0.41 \pm 0.09$ & $14.7^{+0.1}_{-0.2}$ & \ok$0.05^{+0.09}_{-0.05}$ & \ok$9.58^{+0.07}_{-0.06}$ & \ok$0.53^{+0.38}_{-0.28}$ & \ok$0.16^{+0.19}_{-0.09}$ \\
 & Gaussian & $-0.30 \pm 0.09$ & $-0.33 \pm 0.09$ & $14.6^{+0.1}_{-0.2}$ & \ok$0.09^{+0.14}_{-0.08}$ & \ok$9.62^{+0.09}_{-0.09}$ & \ok$0.61^{+0.31}_{-0.24}$ & \ok$0.16^{+0.12}_{-0.07}$ \\
 & Gaussian 2 & $-0.27 \pm 0.09$ & $-0.10 \pm 0.09$ & $13.8^{+0.2}_{-0.2}$ & \ok$0.09^{+0.15}_{-0.09}$ & \ok$9.63^{+0.10}_{-0.09}$ & \ok$0.77^{+0.21}_{-0.35}$ & \ok$0.14^{+0.12}_{-0.05}$ \\
 & Gaussian 3 & $-0.36 \pm 0.09$ & $-0.24 \pm 0.09$ & $14.2^{+0.2}_{-0.3}$ & \ok$0.08^{+0.11}_{-0.07}$ & \ok$9.58^{+0.09}_{-0.07}$ & \ok$0.19^{+0.50}_{-0.07}$ & \ok$0.41^{+0.13}_{-0.32}$ \\
 & Real, $+64$\,s & $-0.30 \pm 0.09$ & $-0.56 \pm 0.09$ & $14.6^{+0.1}_{-0.2}$ & \ok$0.07^{+0.10}_{-0.06}$ & \ok$9.58^{+0.07}_{-0.06}$ & \ok$0.31^{+0.48}_{-0.14}$ & \ok$0.27^{+0.17}_{-0.20}$ \\
\midrule
\texttt{IMRPhenomXE} & Injected & -- & -- & $17.3$ & $0.22$ & $9.52$ & $0.48$ & $0.15$ \\
XE maxL & Zero noise & $+0.14 \pm 0.09$ & $+0.53 \pm 0.10$ & $17.1^{+0.1}_{-0.2}$ & \ok$0.17^{+0.06}_{-0.14}$ & \ok$9.58^{+0.09}_{-0.07}$ & \ok$0.57^{+0.36}_{-0.21}$ & \ok$0.14^{+0.13}_{-0.08}$ \\
 & Gaussian & $-0.11 \pm 0.10$ & $+0.11 \pm 0.10$ & $18.4^{+0.2}_{-0.2}$ & \ok$0.14^{+0.09}_{-0.13}$ & \ok$9.58^{+0.08}_{-0.06}$ & \ok$0.71^{+0.26}_{-0.29}$ & \ok$0.11^{+0.11}_{-0.05}$ \\
 & Real, $+64$\,s & $+0.40 \pm 0.09$ & $+0.17 \pm 0.10$ & $17.0^{+0.1}_{-0.2}$ & \no$0.16^{+0.05}_{-0.11}$ & \no$9.61^{+0.10}_{-0.08}$ & \ok$0.79^{+0.18}_{-0.43}$ & \ok$0.12^{+0.18}_{-0.05}$ \\
\midrule
\texttt{SEOBNRv5EHM} & Injected & -- & -- & $17.5$ & $0.19$ & $9.58$ & $0.50$ & $0.16$ \\
TEHM maxL & Zero noise & $-0.00 \pm 0.10$ & $+0.38 \pm 0.10$ & $17.3^{+0.1}_{-0.2}$ & \ok$0.14^{+0.07}_{-0.12}$ & \ok$9.61^{+0.08}_{-0.08}$ & \ok$0.64^{+0.31}_{-0.26}$ & \ok$0.13^{+0.13}_{-0.06}$ \\
 & Gaussian & $-0.13 \pm 0.09$ & $+0.21 \pm 0.09$ & $18.7^{+0.2}_{-0.2}$ & \ok$0.11^{+0.11}_{-0.10}$ & \ok$9.59^{+0.09}_{-0.08}$ & \ok$0.83^{+0.15}_{-0.46}$ & \ok$0.09^{+0.18}_{-0.04}$ \\
 & Real, $+64$\,s & $+0.20 \pm 0.10$ & $+0.17 \pm 0.10$ & $18.3^{+0.1}_{-0.2}$ & \ok$0.12^{+0.07}_{-0.09}$ & \no$9.66^{+0.07}_{-0.08}$ & \ok$0.76^{+0.22}_{-0.34}$ & \ok$0.15^{+0.12}_{-0.05}$ \\
\midrule
\texttt{IMRPhenomTEHM} & Injected & -- & -- & $17.3$ & $0.19$ & $9.58$ & $0.50$ & $0.16$ \\
TEHM maxL & Zero noise & $-0.04 \pm 0.09$ & $+0.31 \pm 0.09$ & $17.1^{+0.1}_{-0.2}$ & \ok$0.13^{+0.08}_{-0.11}$ & \ok$9.62^{+0.08}_{-0.08}$ & \ok$0.62^{+0.32}_{-0.25}$ & \ok$0.14^{+0.13}_{-0.07}$ \\
 & Gaussian & $-0.09 \pm 0.09$ & $+0.18 \pm 0.09$ & $18.5^{+0.2}_{-0.2}$ & \ok$0.13^{+0.09}_{-0.12}$ & \ok$9.61^{+0.10}_{-0.09}$ & \ok$0.82^{+0.16}_{-0.50}$ & \ok$0.10^{+0.21}_{-0.05}$ \\
 & Real, $+64$\,s & $-0.03 \pm 0.09$ & $+0.02 \pm 0.09$ & $18.0^{+0.1}_{-0.2}$ & \ok$0.11^{+0.07}_{-0.09}$ & \no$9.67^{+0.06}_{-0.08}$ & \ok$0.71^{+0.25}_{-0.32}$ & \ok$0.16^{+0.13}_{-0.05}$ \\
\midrule
\texttt{IMRPhenomTEHM} & Injected & -- & -- & $69.8$ & $0.19$ & $9.58$ & $0.50$ & $0.16$ \\
TEHM maxL & Zero noise & $+17.55 \pm 0.12$ & $+18.02 \pm 0.12$ & $69.7^{+0.0}_{-0.1}$ & \ok$0.18^{+0.01}_{-0.02}$ & \ok$9.59^{+0.02}_{-0.02}$ & \ok$0.49^{+0.06}_{-0.04}$ & \ok$0.18^{+0.03}_{-0.03}$ \\
$d_L = 168.1$\,Mpc & Gaussian & $+16.68 \pm 0.12$ & $+16.87 \pm 0.12$ & $71.0^{+0.0}_{-0.1}$ & \no$0.21^{+0.01}_{-0.01}$ & \no$9.55^{+0.02}_{-0.02}$ & \ok$0.55^{+0.13}_{-0.06}$ & \ok$0.14^{+0.03}_{-0.04}$ \\
$\rho_{\rm opt} = 70$ & Real, $+64$\,s & $+16.21 \pm 0.12$ & $+15.85 \pm 0.12$ & $70.4^{+0.0}_{-0.1}$ & \no$0.16^{+0.01}_{-0.01}$ & \no$9.62^{+0.02}_{-0.02}$ & \ok$0.48^{+0.06}_{-0.04}$ & \no$0.19^{+0.03}_{-0.03}$ \\
\midrule
\event{} & Data & $+1.27 \pm 0.10$ & $+1.08 \pm 0.10$ & $17.2^{+0.1}_{-0.2}$ & $0.18^{+0.05}_{-0.07}$ & $9.60^{+0.08}_{-0.08}$ & $0.62^{+0.30}_{-0.18}$ & $0.14^{+0.09}_{-0.06}$ \\
\bottomrule
\end{tabular}
\end{table*}
\section{Significance study}
\label{sm:significance}
\paragraph*{Set-up.}
We inject the maxL SEOBNRv5PHM template of the event ($m_1=14.36\,M_\odot$, $m_2=8.66\,M_\odot$, $\chi_{\rm eff}=0.10$, $\chi_p=0.62$, $d_L=537$\,Mpc, $\rho=17.3$) into 300 consecutive 8\,s stretches of real H1 and L1 data. The stretches cover $-1208$ to $+1240$\,s around the event and exclude the $\pm32$\,s around the trigger. As the eccentric counterpart, we inject the maxL SEOBNRv5EHM template ($\eten=0.21$, $\rho=17.4$) into the same 300 stretches. Each stretch, regardless of the injected model, is analysed with \XE{}, \XAS{} and \XP{} with the event configuration although for the SEOBNRv5EHM we use a different chirp mass prior for the three models from the default $\mathcal{M} \in [9.5, 9.9]$ to $\mathcal{M} \in [9.0, 10.0]$ to avoid railing. Additionally, we also do a smaller analysis (due to limited computational resources) injecting SEOBNRv5EHM and SEOBNRv5PHM into 100 stretches and recovering with \TEHM{} and \THM{} as its QC counterpart, to see the effect of higher modes in the analysis.

\paragraph*{Glitches.}
We identified non-Gaussian transients with \textsc{pycWB}~\cite{pycWB} in $\pm2$\,h around the event, which yields 331 "glitch candidates", none of them GW-like. At least one "glitch candidate" overlaps the analysis segment in 62 of the 300 stretches. \textsc{pycWB} separates the time--frequency energy of each candidate into a part coherent across detectors, as expected for a GW, and an incoherent residual; the normalized loudness is the residual excess energy above the Gaussian-noise expectation, normalized to act as an SNR-like measure of the glitch. We discard the 20 stretches with a candidate of loudness $\geq25$, that overlaps the analysis segment by $\geq0.4$\,s. Therefore, from the 300 eccentric injections, discarding those "glitched" stretches leaves 280.

\paragraph*{Results.}

With $\Lambda=\BXEXAS$ and $\Lambda_{\rm obs}=1.27\pm 0.10$ its value on the data, only 1 of the 280 QC injections reaches $\Lambda\geq\Lambda_{\rm obs}$. The frequentist probability that noise makes a QC signal reach a Bayes factor at least as large as the observed one is therefore $P_{\rm qc} = P(\Lambda\geq\Lambda_{\rm obs}\mid H_{\rm qc}) = 1/280 = 0.0036$ (or $\approx 2.7\sigma$ in Gaussian-equivalent significance, where $\sigma$ is the standard-deviation; see  \cref{tab:false_alarm_tehm}). This is a local probability, which does not account for the selection of \event{} among the events of Ref.~\cite{Razkin2026}; it is therefore a lower bound on the global false-positive probability (see \cref{sm:SelectionEffects}). For the eccentric injections, $P_{\rm ecc} = P(\Lambda\geq\Lambda_{\rm obs}\mid H_{\rm ecc}) = 95/280 = 0.34$. A Bayes factor as large as the observed one is therefore $R = P_{\rm ecc}/P_{\rm qc} =95$ times more likely for an eccentric signal than for a QC one. Lowering the threshold by the sampling error of $\Lambda_{\rm obs}$, to $\Lambda \geq 1.18$, gives $P_{\rm qc} = 2/280 = 0.007$ and $P_{\rm ecc} = 0.36$, and $R = 51$. With the more stable kernel-density estimate (KDE) of the distributions, the eccentric nonprecessing-spin vs QC nonprecessing-spin ratios are $R = 78$ and $66$ for the two thresholds, respectively. The results are summarized in \cref{tab:false_alarm_tehm}, but overall they seem to indicate that a Bayes factor as high as the observed one is 50 to 100 times more likely under the eccentric hypothesis than under the QC one. 

\begin{table*}
\centering
\caption{Significance study in real-noise stretches around \event. The QC SEOBNRv5PHM and the eccentric SEOBNRv5EHM maxL templates of \event{} are injected in stretches of real noise and recovered with \XE{} against \XAS{} (XE/XAS) and IMRPhenomXP (XE/XP), and with IMRPhenomTEHM against IMRPhenomTHM (TEHM/THM). Columns: $\mathcal{B}$ models, recovery models for the Bayes factor; $\Lambda^*$, the threshold on $\log_{10}\mathcal{B}$, i.e.\ its value on \event{} (first row of each block) or that value minus its statistical error (second row). QC block (SEOBNRv5PHM injections): $k/N$, the number $k$ of the $N$ injections with $\log_{10}\mathcal{B} \geq \Lambda^*$; $P_{\rm qc} = k/N$, the false-positive probability, i.e.\ the probability that a QC signal like \event{} gives $\log_{10}\mathcal{B} \geq \Lambda^*$; $Z = \Phi^{-1}(1 - P_{\rm qc})$, the one-sided Gaussian-equivalent significance, with $\Phi$ the standard normal cumulative distribution function; $P_{\rm qc,KDE}$ and $Z_{\rm KDE}$, the same quantities from a Gaussian kernel-density estimate of the distribution of $\log_{10}\mathcal{B}$. Eccentric block (SEOBNRv5EHM injections): $k/N$, $P_{\rm ecc}$ and $P_{\rm ecc,KDE}$, the same quantities for an eccentric signal. Last two columns: the ratio $R = P_{\rm ecc}/P_{\rm qc}$, from the counts and from the KDEs ($R_{\rm KDE}$), i.e.\ how many times more likely $\log_{10}\mathcal{B} \geq \Lambda^*$ is if the signal is eccentric than if it is QC.}
\small
\setlength{\tabcolsep}{4pt}
\begin{tabular}{llcccccccc|cc}
\toprule
 & & \multicolumn{5}{c}{quasi-circular (SEOBNRv5PHM)} & \multicolumn{3}{c|}{eccentric (SEOBNRv5EHM)} & \multicolumn{2}{c}{$R = P_{\rm ecc}/P_{\rm qc}$} \\
\cmidrule(lr){3-7} \cmidrule(lr){8-10} \cmidrule(lr){11-12}
$\mathcal{B}$ models & $\Lambda^*$ & $k/N$ & $P_{\rm qc}$ & $Z$ & $P_{\rm qc,KDE}$ & $Z_{\rm KDE}$ & $k/N$ & $P_{\rm ecc}$ & $P_{\rm ecc,KDE}$ & $k/N$ & KDE \\
\midrule
XE/XAS & $1.27$ & $1/280$ & $0.0036$ & $2.69$ & $0.0044$ & $2.62$ & $95/280$ & $0.34$ & $0.34$ & $95$ & $78$ \\
 & $1.18$ & $2/280$ & $0.0071$ & $2.45$ & $0.0057$ & $2.53$ & $102/280$ & $0.36$ & $0.37$ & $51$ & $66$ \\
\midrule
XE/XP & $1.08$ & $2/280$ & $0.0071$ & $2.45$ & $0.0071$ & $2.45$ & $123/280$ & $0.44$ & $0.45$ & $62$ & $64$ \\
 & $0.99$ & $2/280$ & $0.0071$ & $2.45$ & $0.0092$ & $2.36$ & $135/280$ & $0.48$ & $0.49$ & $68$ & $53$ \\
\midrule
TEHM/THM & $1.32$ & $1/94$ & $0.011$ & $2.30$ & $0.0059$ & $2.52$ & $29/94$ & $0.31$ & $0.32$ & $29$ & $54$ \\
 & $1.22$ & $1/94$ & $0.011$ & $2.30$ & $0.0088$ & $2.37$ & $29/94$ & $0.31$ & $0.35$ & $29$ & $39$ \\
\bottomrule
\end{tabular}
\label{tab:false_alarm_tehm}
\end{table*}

\begin{figure}[h]
    \centering
    \begin{minipage}[t]{0.49\textwidth}
        \centering
        \includegraphics[width=\textwidth]{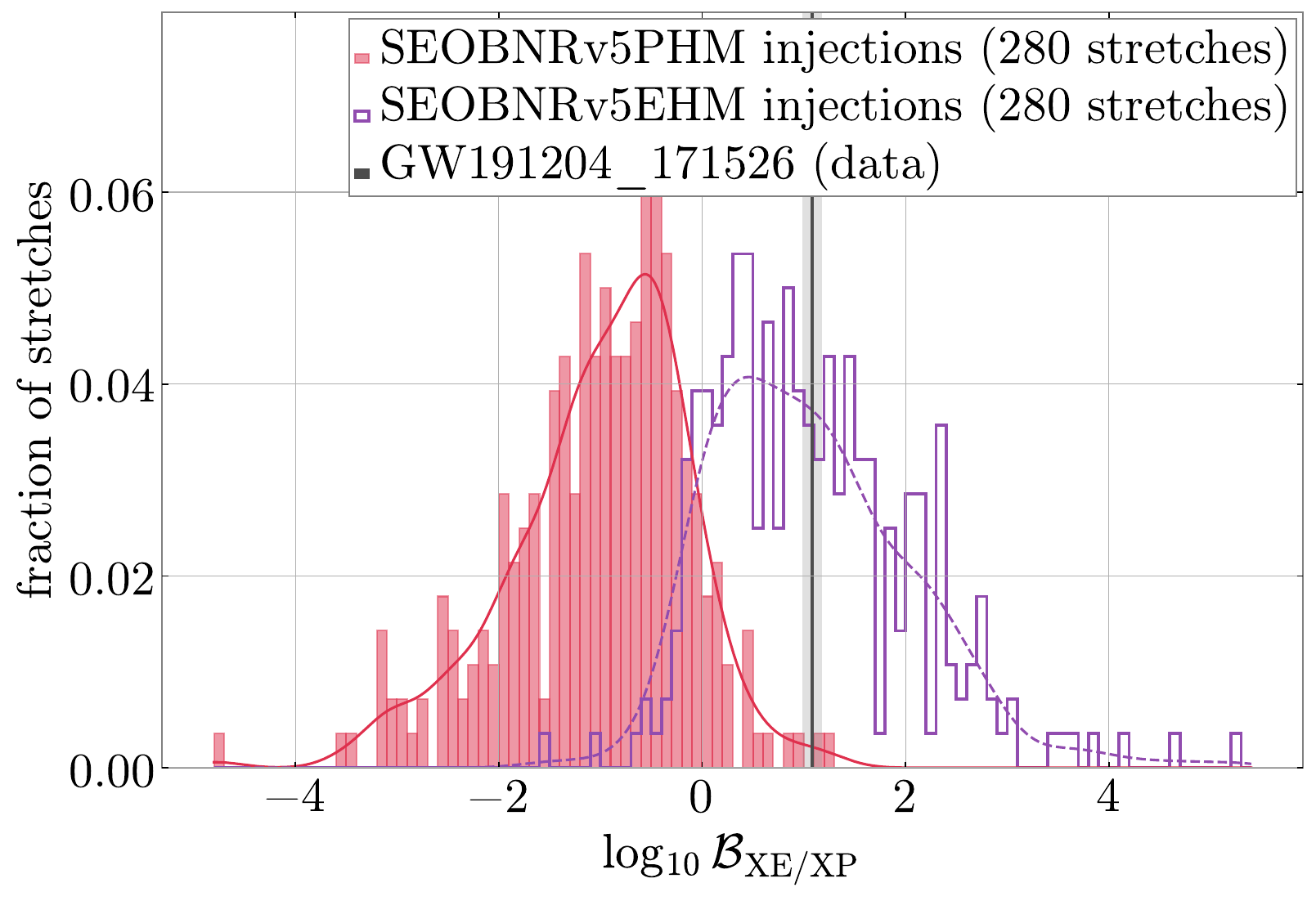}\\
        (a) \XE{} vs \XP{}
    \end{minipage}\hfill
    \begin{minipage}[t]{0.49\textwidth}
        \centering
        \includegraphics[width=\textwidth]{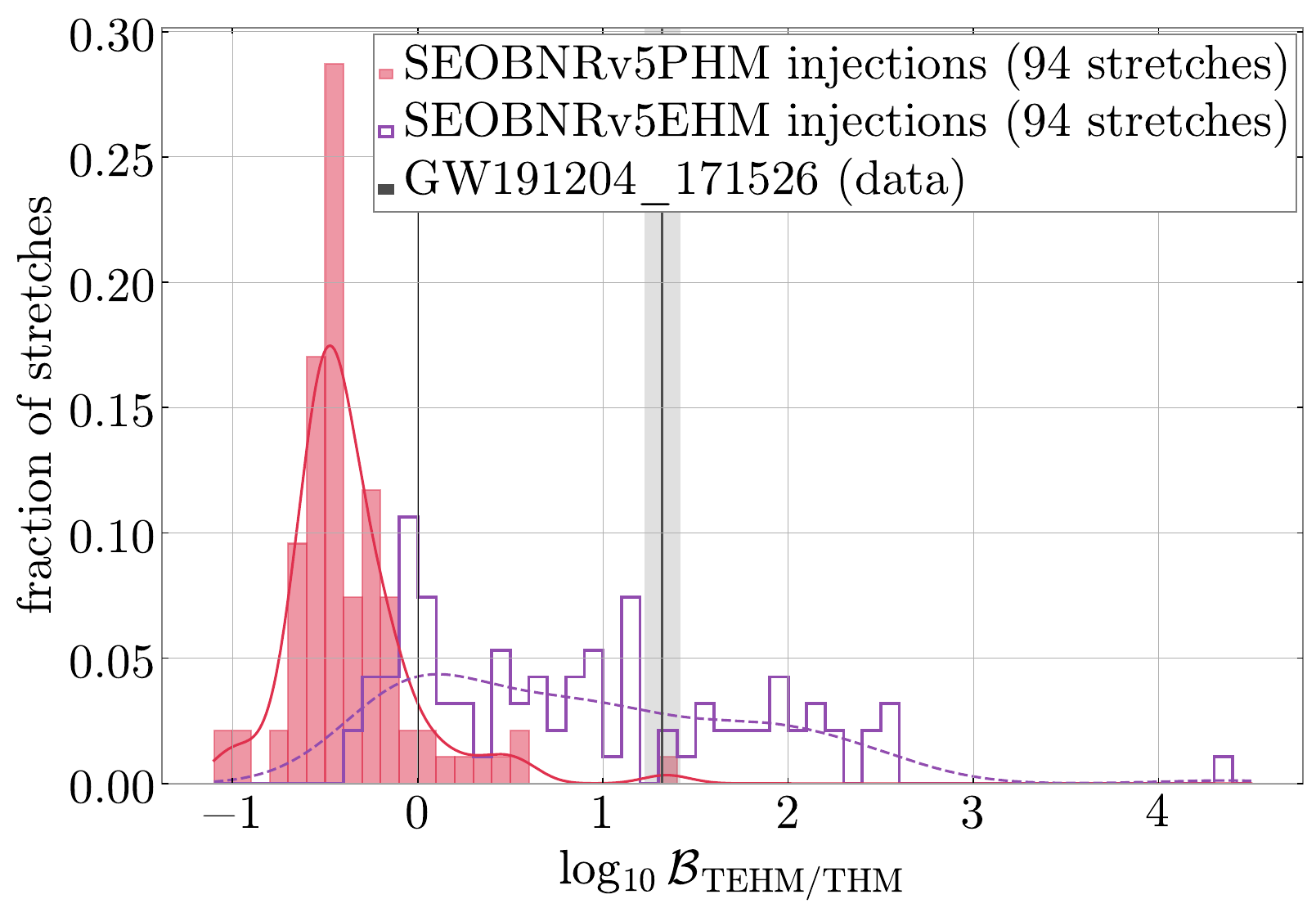}\\
        (b) \TEHM{} vs \THM{}
    \end{minipage}
    \caption{Distribution of the Bayes factor for the QC (SEOBNRv5PHM) and eccentric (SEOBNRv5EHM) signals injected in real noise around \event. (a) $\BXEXP$, recovered with \XE{} and \XP{} (280 QC and eccentric injections). (b) $\log_{10}\mathcal{B}_{\rm TEHM/THM}$, recovered with \TEHM{} and \THM{} (94 QC and eccentric injections). Solid red and purple dashed curves: KDEs of each distribution. The vertical line is the value on the data and the grey band its statistical error.}
    \label{fig:false_alarm_models}
\end{figure}

\paragraph*{Other model pairs.}
We repeated the study with \XE{} against the precessing QC \XP{} model, on the same 280 stretches as before, and with \TEHM{} against \THM{}, on 94 stretches (\cref{fig:false_alarm_models}). Against \XP{} the QC distribution shifts to negative values (peaks at $\BXEXP \sim -0.7$). The eccentric distribution peaks at $\BXEXP \sim 0.5$. Now 2 of the 280 QC stretches reach the $\BXEXP=1.08\pm 0.10$ of the data ($P_{\rm qc}=0.007$), against 123 of the 280 eccentric ones ($P_{\rm ecc}=0.44$), a ratio of $\sim60$, similar to the one against \XAS{} (\cref{tab:false_alarm_tehm}). For \TEHM{}/\THM{} (see right panel of \cref{fig:false_alarm_models}) the QC distribution is narrow and concentrated at $\log_{10}\mathcal{B}_{\rm TEHM/THM}\sim-0.5$, while the eccentric one is broad, between $\sim-0.7$ and $3.3$, as for $\BXEXAS$. Only 1 of the 94 QC stretches reaches the Bayes factor value on the event, $\Lambda_{\rm obs} \approx 1.32$ (see \cref{tab:models_all}), thus the probability under the QC injections of such a Bayes factor is $P_{\rm qc}=0.011$, against 29 of the 94 eccentric ones ($P_{\rm ecc}=0.31$), a ratio of $\sim29$ ($\sim 54$ with the KDE). Note that, with 94 stretches $P_{\rm qc}$ cannot go below $1/94\approx0.011$, so this ratio is limited by the number of injections. However, when doing a one-to-one comparison with the results obtained in the same stretches in the previous \XE{} vs \XAS{} analysis, they yield consistent results, which indicates that higher modes do not have a significant impact in our analysis.

\begin{figure}[h]
    \centering
    \begin{minipage}[t]{0.46\textwidth}
        \centering
        \includegraphics[width=\textwidth]{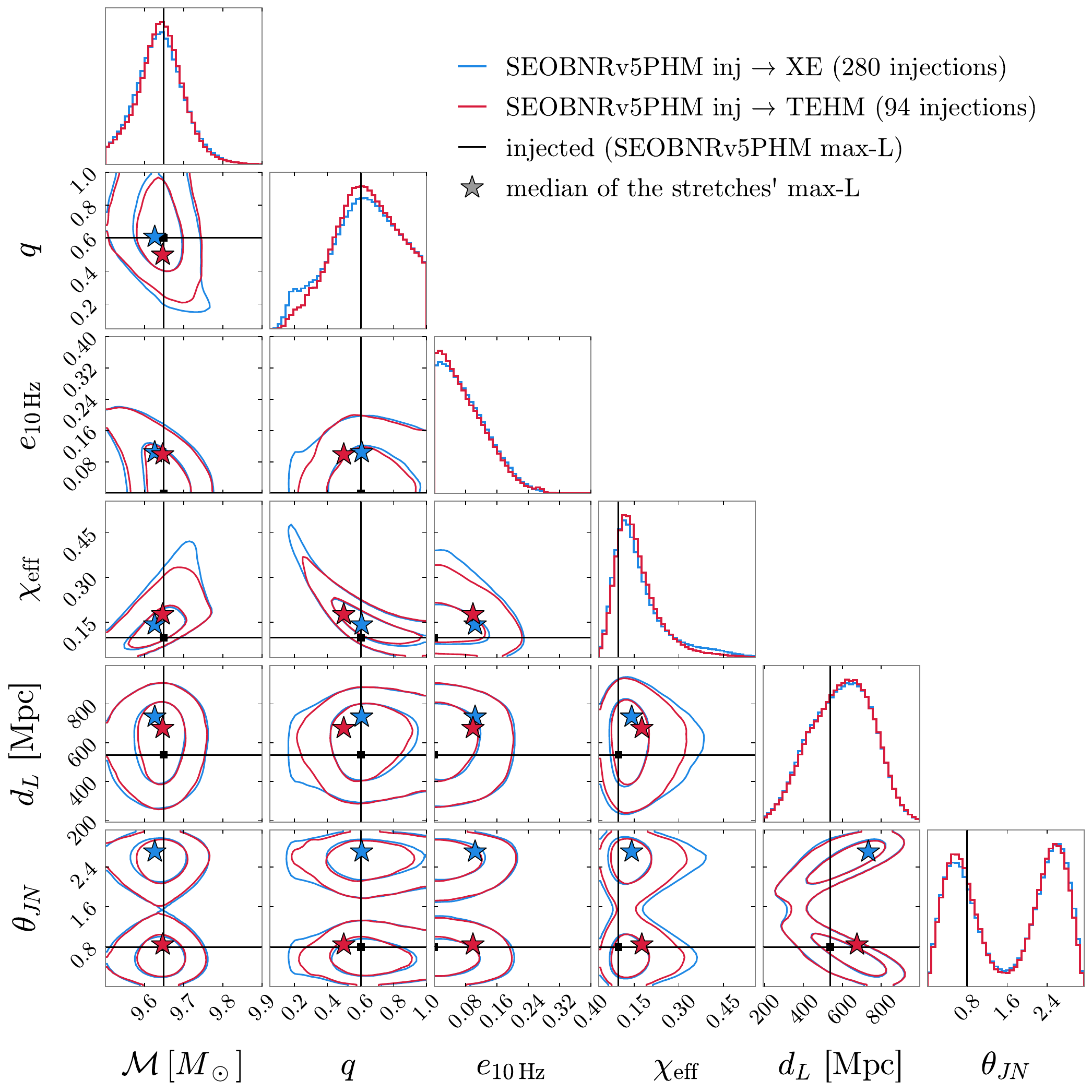}\\
        (a) QC injections (SEOBNRv5PHM)
    \end{minipage}\hspace{0.01\textwidth}
    \begin{minipage}[t]{0.46\textwidth}
        \centering
        \includegraphics[width=\textwidth]{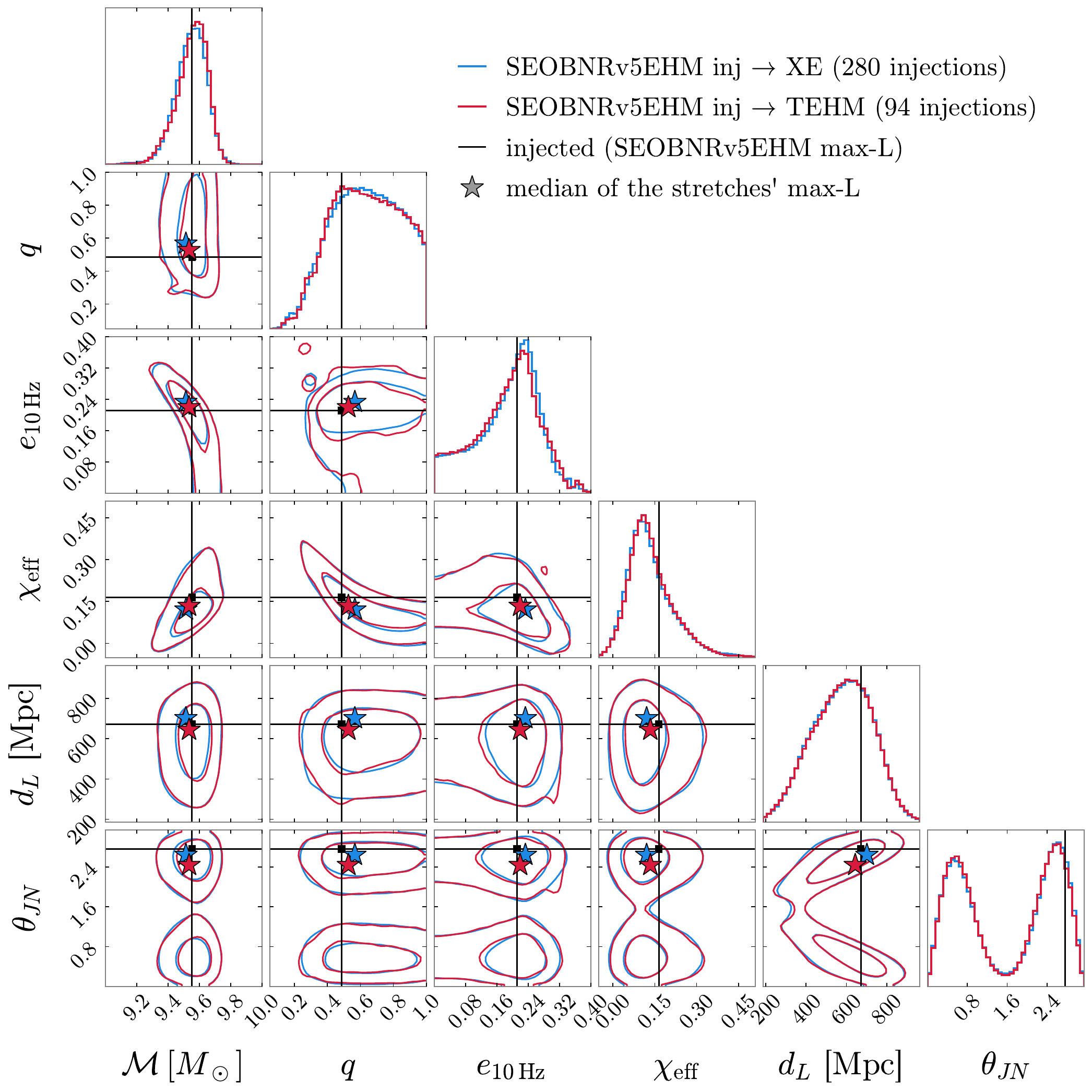}\\
        (b) Eccentric injections (SEOBNRv5EHM)
    \end{minipage}
    \caption{Stacked posteriors of the significance study: the posteriors of all real-noise stretches combined with equal weight, recovered with \XE{} (blue, 280 stretches) and \TEHM{} (red, 94 stretches). Shown are $\cM$, $q$, $\eten$, $\chi_{\rm eff}$, the luminosity distance $d_L$ and the inclination $\theta_{JN}$ (angle between the total angular momentum and the line of sight); $\eten$ is the eccentricity at $f_{\rm ref}=10$\,Hz, $\cM$ the detector-frame chirp mass, $q=m_2/m_1\leq1$ the mass ratio and $\chi_{\rm eff}$ the effective inspiral spin. Contours enclose the 50\% and 90\% credible regions. Black lines: injected values, the maxL parameters of (a) SEOBNRv5PHM and (b) SEOBNRv5EHM on the data.}
    \label{fig:stacked_corner}
\end{figure}

\paragraph*{Parameter recovery.}
To check that the posteriors of the significance study are compatible with the injected signals, we stack them: we draw 4000 samples from the posterior of each stretch ($\sim 33\%$ of the posterior on average), so that every stretch has the same weight, and combine them into a single distribution for each injected waveform and recovery model (\cref{fig:stacked_corner} and \cref{tab:stacked_injections}). For an unbiased analysis the injected values should lie within the bulk of these distributions, and they do for both injection sets and both recovery models, \XE{} and \TEHM{}. For the QC SEOBNRv5PHM injections (\cref{fig:stacked_corner}a) the stacked eccentricity posterior peaks at $\eten=0$, and the chirp mass and mass ratio are centred on the injected values. For the eccentric SEOBNRv5EHM injections (\cref{fig:stacked_corner}b) the stacked eccentricity posterior peaks close to the injected $\eten=0.21$, with a tail to zero from the stretches in which the noise hides the eccentricity: with \XE{} its median and 90\% CI are $0.20^{+0.10}_{-0.17}$. The injected eccentricity lies within the 90\% CI of 85\% of the individual \XE{} posteriors and of 77\% of the \TEHM{} ones. These fractions do not need to be 90\%: the 90\% coverage holds on average over injections drawn from the prior, while here a single set of parameters is injected in different noise realizations. Over all the parameters of \cref{tab:stacked_injections} the fractions range from 73\% to 100\%. For the QC injections, the stacked $\chi_{\rm eff}$ lies slightly above the injected value ($0.14$ against $0.10$ with \XE{}), with fractions of 79\% and 73\%, as the precessing injected signal is recovered with aligned-spin models. In both sets the inclination posterior is bimodal, as expected from the degeneracy between face-on and face-off systems, and the injected $\theta_{JN}$ lies on one of the two modes.

\begin{figure}[h]
    \centering
    \includegraphics[width=0.6\textwidth]{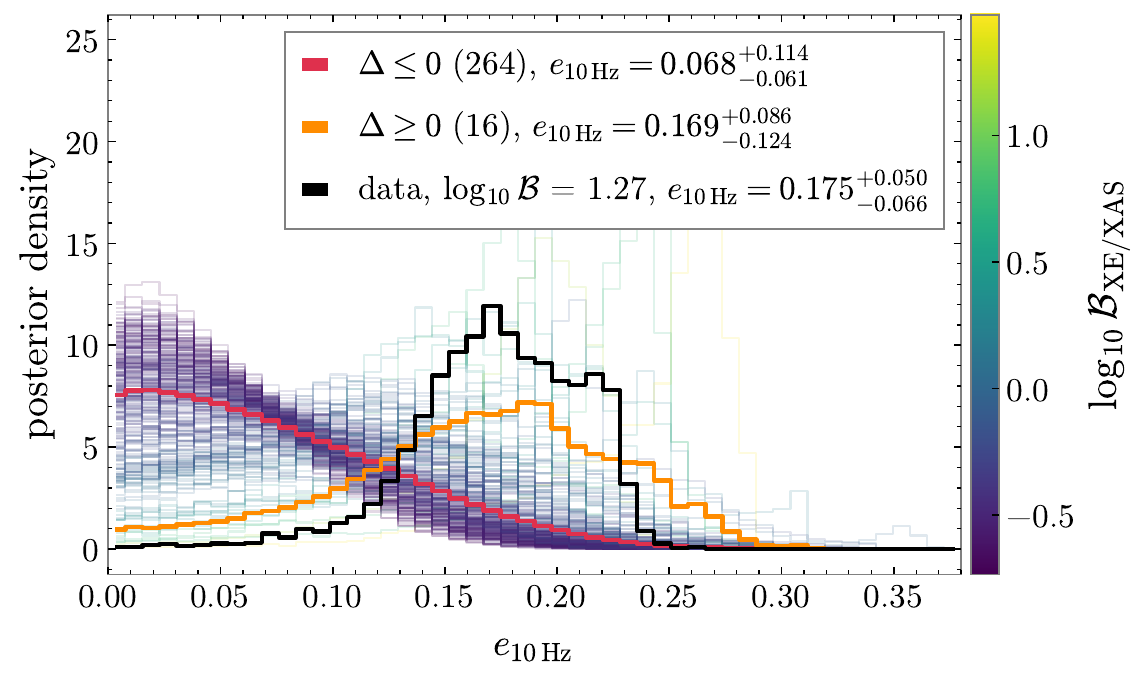}
    \caption{\XE{} eccentricity posteriors ($\eten$, at $f_{\rm ref}=10$\,Hz) for the 280 QC (SEOBNRv5PHM) injections in real noise around \event, coloured by $\BXEXAS$. Thick lines: average posterior of the injections with $\Delta \leq 0$ (red, 264) and $\Delta > 0$ (orange, 16), and posterior on the data (black). $\Delta = \BXEXAS - \delta$, where $\delta$ is the statistical error of $\BXEXAS$ from nested sampling.}
    \label{fig:eccentricity_posteriors}
\end{figure}

\paragraph*{Eccentricity posteriors.}
\Cref{fig:eccentricity_posteriors} shows the \XE{} eccentricity posteriors of the QC injections. Defining $\Delta = \BXEXAS - \delta$, with $\delta$ the statistical error of $\BXEXAS$ from nested sampling, in the 264 injections with $\Delta \leq 0$, i.e.\ where the Bayes factor is negative or compatible with zero, the posteriors are broad and railing towards $\eten = 0$, with mean $0.078$: noise alone does not generate a spurious eccentricity measurement in the vast majority of cases. The remaining 16 injections, which include the two outliers discussed in \cref{sm:outliers}, behave differently. Their posteriors move away from zero and concentrate between $\eten \simeq 0.10$ and $0.25$, with mean $0.163$, close to the $0.173$ we find on the event. When noise makes \XE{} preferred, it does so at eccentricities similar to the one we measure in the real event, so the eccentricity posterior by itself does not tell \event{} apart from a QC signal in noise.

\begin{table*}[htbp]
\centering
\small
\renewcommand{\arraystretch}{1.25}
\caption{Parameter recovery in the significance study. For each injected waveform and recovery model, the stacked posterior of the real-noise stretches (equal weight per stretch: 4000 samples; median and 90\% credible interval) and the fraction of stretches whose own 90\% credible interval contains the injected value (green, darker for higher fractions). Injected values: maximum-likelihood parameters of SEOBNRv5PHM and SEOBNRv5EHM on \event{}, with the luminosity distance re-maximized on the data. SEOBNRv5PHM: 280 (\XE{}) and 94 (\TEHM{}) stretches; SEOBNRv5EHM: 280 (\XE{}, prior $\cM\in[9,10]\,M_\odot$) and 94 (\TEHM{}) stretches. The QC injections have $e=0$, at the edge of the prior, so no fraction is given for $\eten$. $\eten$ is the eccentricity at $f_{\rm ref}=10$\,Hz (for the injection, the SEOBNRv5EHM definition), $\cM$ the detector-frame chirp mass, $q=m_2/m_1\leq1$ the mass ratio, $\chi_{\rm eff}$ the effective inspiral spin, $d_L$ the luminosity distance and $\theta_{JN}$ the inclination.}
\label{tab:stacked_injections}
\begin{tabular}{llcccccc}
\toprule
Injection & Recovery & $\cM\,[M_\odot]$ & $q$ & $\eten$ & $\chi_{\rm eff}$ & $d_L\,[{\rm Mpc}]$ & $\theta_{JN}$ \\
\midrule
SEOBNRv5PHM & Injected & $9.65$ & $0.60$ & $0$ & $0.10$ & $537$ & $0.79$ \\
\cmidrule(l){2-8}
 & \XE{} & $9.64^{+0.11}_{-0.10}$ & $0.63^{+0.32}_{-0.39}$ & $0.07^{+0.12}_{-0.06}$ & $0.14^{+0.24}_{-0.08}$ & $602^{+236}_{-271}$ & $1.90^{+1.00}_{-1.64}$ \\
 & \TEHM{} & $9.64^{+0.10}_{-0.10}$ & $0.64^{+0.31}_{-0.33}$ & $0.07^{+0.12}_{-0.06}$ & $0.15^{+0.17}_{-0.08}$ & $605^{+234}_{-269}$ & $1.84^{+1.04}_{-1.57}$ \\
\cmidrule(l){2-8}
& \multicolumn{7}{l}{\textit{Injected value in the 90\% CI}} \\
 & \XE{} & \cellcolor{ForestGreen!29}92\% & \cellcolor{ForestGreen!39}99\% & -- & \cellcolor{ForestGreen!12}79\% & \cellcolor{ForestGreen!40}100\% & \cellcolor{ForestGreen!40}100\% \\
 & \TEHM{} & \cellcolor{ForestGreen!31}93\% & \cellcolor{ForestGreen!39}99\% & -- & \cellcolor{ForestGreen!4}73\% & \cellcolor{ForestGreen!40}100\% & \cellcolor{ForestGreen!40}100\% \\
\midrule
SEOBNRv5EHM & Injected & $9.55$ & $0.49$ & $0.21$ & $0.17$ & $671$ & $2.76$ \\
\cmidrule(l){2-8}
 & \XE{} & $9.55^{+0.14}_{-0.18}$ & $0.63^{+0.32}_{-0.33}$ & $0.20^{+0.10}_{-0.17}$ & $0.12^{+0.18}_{-0.10}$ & $584^{+224}_{-254}$ & $1.97^{+0.93}_{-1.71}$ \\
 & \TEHM{} & $9.58^{+0.12}_{-0.07}$ & $0.63^{+0.32}_{-0.31}$ & $0.18^{+0.07}_{-0.15}$ & $0.14^{+0.16}_{-0.07}$ & $590^{+226}_{-259}$ & $1.90^{+1.00}_{-1.64}$ \\
\cmidrule(l){2-8}
& \multicolumn{7}{l}{\textit{Injected value in the 90\% CI}} \\
 & \XE{} & \cellcolor{ForestGreen!17}83\% & \cellcolor{ForestGreen!15}81\% & \cellcolor{ForestGreen!20}85\% & \cellcolor{ForestGreen!27}90\% & \cellcolor{ForestGreen!35}96\% & \cellcolor{ForestGreen!40}100\% \\
 & \TEHM{} & \cellcolor{ForestGreen!27}90\% & \cellcolor{ForestGreen!7}75\% & \cellcolor{ForestGreen!9}77\% & \cellcolor{ForestGreen!32}94\% & \cellcolor{ForestGreen!33}95\% & \cellcolor{ForestGreen!27}90\% \\
\bottomrule
\end{tabular}
\end{table*}
\section{Outliers}
\label{sm:outliers}
\begin{figure}[h]
    \centering
    \includegraphics[width=\textwidth]{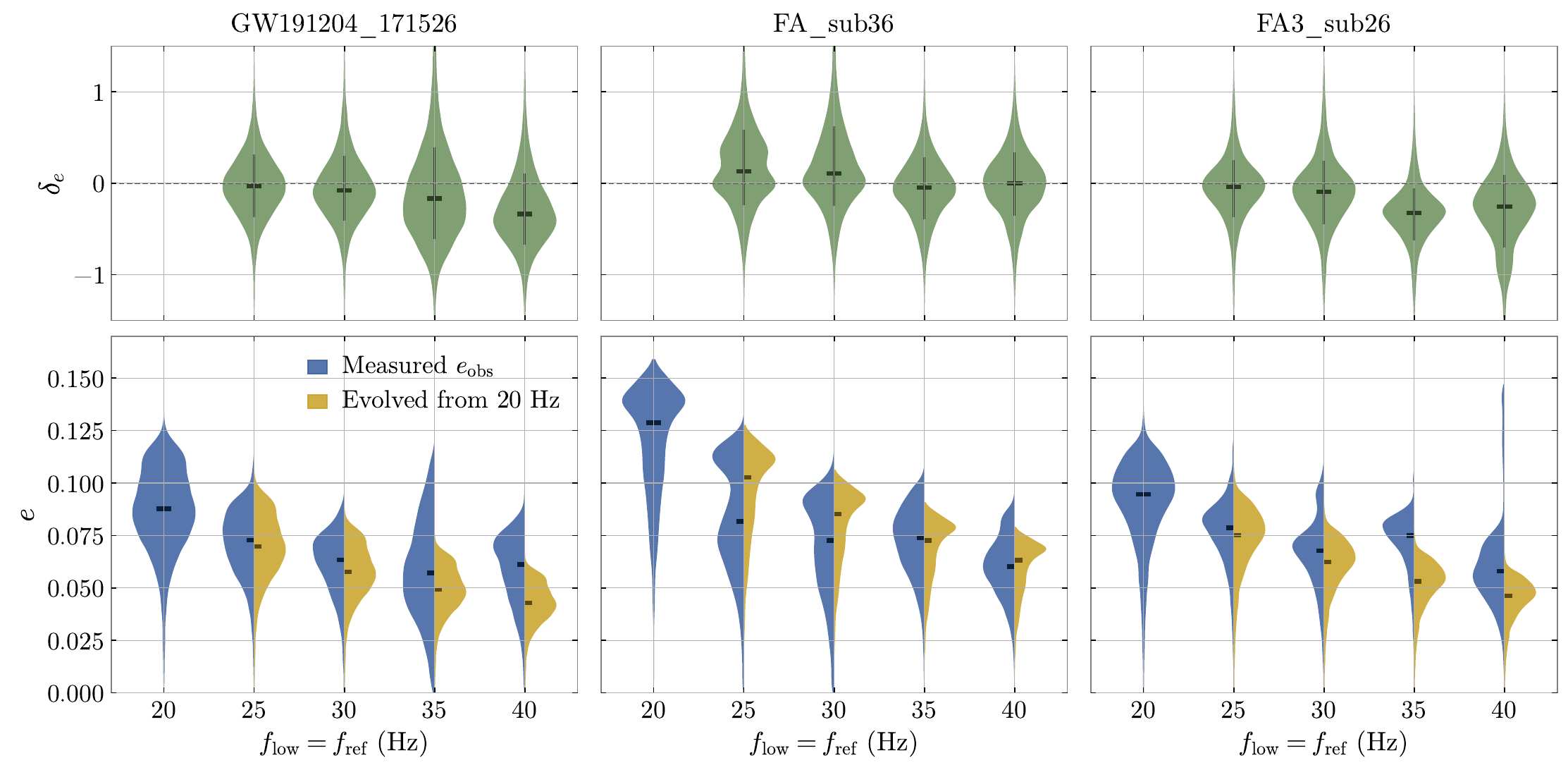}
    \caption{Eccentricity evolution test of \event{} (left) and of the two false-positive outliers, FA\_sub36 (center) 
    and FA3\_sub26 (right). Each \XE{} analysis starts the likelihood at $f_{\rm low}=f_{\rm ref}$ and generates the waveform from $f_{\rm min}=10$\,Hz. The 20\,Hz
    posterior is evolved with the secular dynamics of \XE{} to every other $f_{\rm ref}$ and compared with the
    eccentricity measured there. Top: $\delta_e$; the vertical line marks the 68\% interval. Bottom: measured (blue,
    left) and evolved (yellow, right) eccentricity posteriors. The blue posteriors were analysed with
    $f_{\rm low}=f_{\rm ref}$, while the reference is the evolved posterior for all three. For \event{} it differs a little
    from the reference of \cref{fig:eect}, which repeats the parameter estimation again for each $f_{\rm ref}$.}
    \label{fig:eect_outliers}
\end{figure}

The false-positive probability of \cref{sm:significance} rests on the two QC stretches that reach or approach the data's Bayes factor. Neither contains a \textsc{pycWB} candidate in its analysis segment, and both have a network SNR similar to the event's. We therefore analyse them in the same way as the event. We repeat the \XE{} analysis in each detector alone, and run the eccentricity evolution test on both. Note that, in this test unlike in \cref{fig:eect} and Ref. \cite{Bhat_2025}, the $e_{GR}$ is obtained by evolving the 20\,Hz \XE{} posterior to each $f_{\rm ref}$ with the secular dynamics of \XE{}. In \cref{fig:eect} a new parameter-estimation run was performed at each $f_{\rm ref}$ while in Ref. \cite{Bhat_2025} they evolve using 3PN evolution equations based on Ref. \cite{Moore_2016}. This is done for both stretches and for the event (\cref{fig:eect_outliers}), when comparing both techniques that we have used to get the event's $e_{GR}$, the medians of $\delta_e$ agree to within 0.02 at every $f_{\rm ref}$, much less than the width of the 68\% intervals ($\gtrsim0.65$). \Cref{tab:outliers} compares both stretches with the data, and \cref{tab:outliers_models} compares their posteriors with the eccentric (\XE{}) and QC (\XP{}, \XAS{}) models.

\begin{table}[htbp]
\centering
\small
\renewcommand{\arraystretch}{1.25}
\caption{The 2 QC false-positive stretches with the highest Bayes factors, against \event. The injected signal is the maxL SEOBNRv5PHM template ($\mathcal{M}=9.65\,M_\odot$, $q=0.60$, $\chi_{\rm eff}=0.10$, $\chi_p=0.62$, $e=0$). Posteriors (medians and 90\% credible intervals) are those of \XE{}, where $\eten$ is the eccentricity at $f_{\rm ref}=10$\,Hz, $\mathcal{M}$ the detector-frame chirp mass, $q=m_2/m_1\leq1$ the mass ratio, $\chi_{\rm eff}$ the effective inspiral spin; L1 and H1 rows are single-detector analyses of the same 8\,s of data, and $\rho_{\rm mf}$ is the posterior median of the \XE{} run. $\Delta\ln\mathcal{L}$ is the difference between the \XE{} and \XAS{} maxL templates (time and distance re-maximized). The network posteriors of $\eten$, $\mathcal{M}$, $q$ and $\chi_{\rm eff}$ for \XE{}, \XP{} and \XAS{} are given in \cref{tab:outliers_models}.}
\label{tab:outliers}
\begin{tabular}{lccc}
\toprule
 & FA\_sub36 & FA3\_sub26 & \event{} \\
\midrule
$t-t_{\rm event}$ [s] & $-144$ & $-1008$ & 0 \\
$\rho_{\rm mf}$ (H1\,+\,L1) & 18.4 & 17.5 & 17.2 \\
$\rho_{\rm mf}$ (L1 / H1 alone) & 15.6 / 9.4 & 14.5 / 9.8 & 13.8 / 10.3 \\
\midrule
$\BXEXAS$ (H1\,+\,L1) & $1.48 \pm 0.10$ & $1.20 \pm 0.10$ & $1.27 \pm 0.10$ \\
$\BXEXAS$ (L1 alone) & $0.31 \pm 0.08$ & $1.13 \pm 0.08$ & $0.46 \pm 0.08$ \\
$\BXEXAS$ (H1 alone) & $0.09 \pm 0.07$ & $-0.36 \pm 0.07$ & $-0.16 \pm 0.07$ \\
\midrule
$\eten$ (H1\,+\,L1) & $0.26^{+0.02}_{-0.11}$ & $0.19^{+0.04}_{-0.09}$ & $0.18^{+0.05}_{-0.07}$ \\
$\eten$ (L1 alone) & $0.18^{+0.08}_{-0.14}$ & $0.19^{+0.05}_{-0.09}$ & $0.16^{+0.06}_{-0.11}$ \\
$\eten$ (H1 alone) & $0.16^{+0.11}_{-0.14}$ & $0.09^{+0.13}_{-0.08}$ & $0.13^{+0.11}_{-0.11}$ \\
\midrule
$\Delta\ln\mathcal{L}$ H1L1 (H1 / L1) & 10.6 (3.6 / 7.0) & 5.5 ($-0.4$ / 5.9) & 6.5 (2.7 / 3.8) \\
\midrule
Eccentricity evolution test & passed & failed (35\,Hz) & passed \\
\bottomrule
\end{tabular}
\end{table}
\begin{table*}[htbp]
\centering
\small
\setlength{\tabcolsep}{4pt}
\renewcommand{\arraystretch}{1.25}
\colorlet{recov}{ForestGreen!18}
\colorlet{norecov}{BrickRed!22}
\providecommand{\ok}{\cellcolor{recov}}
\providecommand{\no}{\cellcolor{norecov}}
\caption{The two quasi-circular false-alarm stretches of Table~\ref{tab:outliers} (time from \event{} in the first column) recovered with \XE{}, \XP{} and \XAS{} (H1\,+\,L1). The injected signal is the maximum-likelihood SEOBNRv5PHM QC  template on the data. $\log_{10}\mathcal{B}$ of each model against \XAS{}, with the nested-sampling errors added in quadrature, the network matched-filter SNR $\rho$ and the medians and 90\% credible intervals. Green (red) cells mark posteriors whose 90\% credible interval contains (excludes) the injected value; for the eccentricity ($e=0$, at the edge of the prior) the 90\% highest-density interval is used instead, marked green when it reaches $e=0$. The eccentricity is only sampled by \XE{}. The last block is \event{} itself (10\,Hz runs). $\mathcal{M}$ is the detector-frame chirp mass, $\eten$ the \XE{} eccentricity at $f_{\rm ref}=10$\,Hz, $q=m_2/m_1\leq1$ the mass ratio and $\chi_{\rm eff}$ the effective inspiral spin.}
\label{tab:outliers_models}
\begin{tabular}{llccccccc}
\toprule
 & $\mathcal{M}$ prior $[M_\odot]$ & & $\log_{10}\mathcal{B}_{\cdot/{\rm XAS}}$ & $\rho$ & $\eten$ & $\mathcal{M}\,[M_\odot]$ & $q$ & $\chi_{\rm eff}$ \\
\midrule
FA\_sub36 &  & Injected & -- & -- & $\simeq 0$ & $9.65$ & $0.60$ & $0.10$ \\
\cmidrule(l){2-9}
$-144$\,s & $[9.5, 9.9]$ & \XE{} & $+1.48 \pm 0.10$ & $18.4^{+0.2}_{-0.3}$ & \no$0.26^{+0.02}_{-0.11}$ & \no$9.55^{+0.10}_{-0.04}$ & \no$0.29^{+0.12}_{-0.05}$ & \no$0.28^{+0.07}_{-0.09}$ \\
 &  & \XP{} & $+0.19 \pm 0.09$ & $18.0^{+0.2}_{-0.2}$ & -- & \ok$9.62^{+0.08}_{-0.07}$ & \ok$0.38^{+0.40}_{-0.15}$ & \ok$0.22^{+0.14}_{-0.13}$ \\
 &  & \XAS{} & -- & $17.9^{+0.1}_{-0.2}$ & -- & \ok$9.65^{+0.08}_{-0.08}$ & \ok$0.44^{+0.47}_{-0.20}$ & \ok$0.21^{+0.17}_{-0.13}$ \\
\cmidrule(l){2-9}
 & $[8, 9.9]$ & \XE{} & $+1.88 \pm 0.10$ & $18.5^{+0.2}_{-0.3}$ & \no$0.29^{+0.02}_{-0.11}$ & \no$9.47^{+0.15}_{-0.08}$ & \no$0.30^{+0.07}_{-0.05}$ & \no$0.25^{+0.08}_{-0.07}$ \\
 &  & \XP{} & $+0.25 \pm 0.10$ & $18.0^{+0.2}_{-0.2}$ & -- & \ok$9.63^{+0.08}_{-0.07}$ & \ok$0.38^{+0.42}_{-0.15}$ & \ok$0.23^{+0.14}_{-0.14}$ \\
 &  & \XAS{} & -- & $17.9^{+0.1}_{-0.2}$ & -- & \ok$9.65^{+0.08}_{-0.08}$ & \ok$0.44^{+0.47}_{-0.20}$ & \ok$0.21^{+0.17}_{-0.13}$ \\
\midrule
FA3\_sub26 &  & Injected & -- & -- & $\simeq 0$ & $9.65$ & $0.60$ & $0.10$ \\
\cmidrule(l){2-9}
$-1008$\,s & $[9.5, 9.9]$ & \XE{} & $+1.20 \pm 0.10$ & $17.5^{+0.1}_{-0.3}$ & \no$0.19^{+0.04}_{-0.09}$ & \ok$9.57^{+0.09}_{-0.06}$ & \ok$0.72^{+0.23}_{-0.19}$ & \ok$0.11^{+0.08}_{-0.04}$ \\
 &  & \XP{} & $+0.08 \pm 0.10$ & $17.2^{+0.2}_{-0.2}$ & -- & \ok$9.66^{+0.05}_{-0.05}$ & \ok$0.68^{+0.27}_{-0.19}$ & \ok$0.15^{+0.08}_{-0.05}$ \\
 &  & \XAS{} & -- & $17.2^{+0.1}_{-0.2}$ & -- & \ok$9.66^{+0.05}_{-0.05}$ & \ok$0.72^{+0.25}_{-0.28}$ & \no$0.14^{+0.09}_{-0.04}$ \\
\midrule
\event{} & $[9.5, 9.9]$ & \XE{} & $+1.27 \pm 0.10$ & $17.2^{+0.1}_{-0.2}$ & $0.18^{+0.05}_{-0.07}$ & $9.60^{+0.08}_{-0.08}$ & $0.62^{+0.30}_{-0.18}$ & $0.14^{+0.09}_{-0.06}$ \\
 &  & \XP{} & $+0.19 \pm 0.09$ & $17.0^{+0.2}_{-0.2}$ & -- & $9.70^{+0.05}_{-0.06}$ & $0.61^{+0.32}_{-0.24}$ & $0.17^{+0.10}_{-0.06}$ \\
 &  & \XAS{} & -- & $16.9^{+0.1}_{-0.2}$ & -- & $9.70^{+0.06}_{-0.06}$ & $0.66^{+0.30}_{-0.29}$ & $0.17^{+0.11}_{-0.05}$ \\
\cmidrule(l){2-9}
 & $[8, 9.9]$ & \XE{} & $+1.24 \pm 0.10$ & $17.2^{+0.1}_{-0.2}$ & $0.18^{+0.05}_{-0.07}$ & $9.59^{+0.09}_{-0.10}$ & $0.59^{+0.31}_{-0.16}$ & $0.14^{+0.09}_{-0.07}$ \\
 &  & \XP{} & $+0.05 \pm 0.10$ & $16.9^{+0.2}_{-0.2}$ & -- & $9.69^{+0.05}_{-0.06}$ & $0.61^{+0.32}_{-0.23}$ & $0.17^{+0.10}_{-0.06}$ \\
 &  & \XAS{} & -- & $16.9^{+0.1}_{-0.2}$ & -- & $9.70^{+0.05}_{-0.06}$ & $0.66^{+0.30}_{-0.28}$ & $0.17^{+0.11}_{-0.05}$ \\
\bottomrule
\end{tabular}
\end{table*} %

\paragraph*{FA\_sub36.}

This stretch, 144\,s before the event (GPS time 1259514800), has the highest Bayes factor of all the QC injections, $\BXEXAS=1.48\pm 0.10$, although each detector alone gives only $0.31 \pm 0.08$ (L1) and $0.09 \pm 0.07$ (H1). It passes the eccentricity evolution test at $f_{\rm ref}=25$--$40$\,Hz: $\delta_e$ is consistent with zero at 68\% credibility at every frequency (center panels of \cref{fig:eect_outliers}). Its \XE{} posterior, however, rails against the lower edge of the chirp-mass prior, $\mathcal{M}\geq9.5\,M_\odot$ (\cref{tab:outliers_models}). Rerunning it and the event with $\mathcal{M}\in[8, 9.9]\,M_\odot$ (\cref{sm:robustness}), 66\% of the \XE{} posterior lies below $9.5\,M_\odot$ (6\% for the event) and the Bayes factor rises to $\BXEXAS=1.88\pm0.10$, while the event's stays at $1.24\pm0.10$. These \XE{} posteriors are inconsistent with the injection: $q$ is half the injected value, $\chi_{\rm eff}$ about 2.5 times it, and $\eten=0.29^{+0.02}_{-0.11}$, with no eccentricity injected, exceeds the event's. The noise biases only the eccentric model: \XP{} and \XAS{} recover the injected $\mathcal{M}$, $q$ and $\chi_{\rm eff}$. Since FA\_sub36 passes both the single-detector and the eccentricity evolution tests, it is a remarkable false positive in \cref{sm:significance}, and it shows that the event's parameters could be biased by noise in the same way. If \event{} were a QC signal in noise, its QC posteriors would be the reliable ones; they agree with the \XE{} ones in $q$ and $\chi_{\rm eff}$ and differ only by $\simeq0.1\,M_\odot$ ($\simeq1\%$) in $\mathcal{M}$, so a noise origin would mainly affect the eccentricity we report.

\paragraph*{FA3\_sub26.}
This stretch, 1008\,s before the event (GPS time 1259513936), has a smaller Bayes factor, $\BXEXAS=1.20\pm0.10$. The inferred parameters (except eccentricity) are consistent with the ones from the event, see \cref{tab:outliers_models}. Still, two features do differ: First, the preference comes from a single detector. L1 alone gives $\BXEXAS=1.13\pm0.08$, almost the whole network value, while H1 alone disfavours eccentricity ($-0.36\pm0.07$). The maxL templates show the same (\XE{} - \XAS{}): \XE{} gains $\Delta\ln\mathcal{L}=5.9$ over \XAS{} in L1 and $-0.4$ in H1. In the event's single-detector analysis the Bayes factors are also unequal ($0.46$ in L1 and $-0.16$ in H1), but the network value ($1.27$) is far above the L1-only one, and the network templates gain likelihood in both detectors (2.7 in H1 and 3.8 in L1, see \cref{tab:outliers}). Second, in the eccentricity evolution test at 35\,Hz the eccentricity measured by FA3\_sub26 exceeds the one evolved from 20\,Hz at 68\% credibility (see \cref{fig:eect_outliers}).

\paragraph*{Summary.}
\enlargethispage{\baselineskip}%
The two outliers show that a QC, precessing signal in real noise can produce \XE{} posteriors and Bayes factors like the event's, but rarely: 1 (2) of 280 stretches at the data's observed $\log_{10} \mathcal{B}$ (value minus its error). In FA3\_sub26 the preference comes from L1 alone and the eccentricity evolution test fails at 35\,Hz, but since these tests cannot reliably reject false positives we keep it in the false-positive estimate, which makes it more conservative. FA\_sub36, instead, passes both tests: at this SNR noise can mimic eccentricity and bias the inferred parameters (\cref{fig:eect_outliers}).

\section{Selection bias}
\label{sm:SelectionEffects}

The evidence presented for \event{} is not sufficient to claim the detection of an eccentric signal. If it were, such a claim would, in addition, have to account for the selection bias, since \event{} was selected as an outlier from the 179 events (153 without reported glitches) analysed in Ref.~\cite{Razkin2026}.

More precisely, the false-positive probability of \cref{sm:significance},

\begin{equation}
    p^0_{\rm qc} \equiv P(\Lambda\geq\Lambda_{\rm obs}\mid H_{\rm qc},\vec\theta_0) = 1/280 \simeq 0.0036 ,
\end{equation}
($\approx 2.7\sigma$; $2/280\simeq0.0071$ for the lowered threshold) is a local one: it is conditioned on the source parameters $\vec\theta_0$ of the QC maxL template of \event{} and on the detector noise around it, and it does not account for the fact that \event{} was selected as the most significant of the $N$ analysed events.

If all $N$ events were QC, the probability that at least one of them reaches a Bayes factor as large as the observed one by chance is

\begin{equation}
    p_{\rm global} = P\Bigl(\bigcup_{i=0}^{N-1} A_i\Bigr),
\end{equation}

where $A_i$ denotes that the $i$-th event reaches $\Lambda_i\geq\Lambda_{\rm obs}$, which happens with probability

\begin{equation}
p^i_{\rm qc} \equiv P(\Lambda\geq\Lambda_{\rm obs}\mid H_{\rm qc},\vec\theta_i) \simeq \frac{1}{M_i}\sum_{j=1}^{M_i}\Theta\left(\Lambda_{ij}-\Lambda_{\rm obs}\right).
\end{equation}

Here $\vec\theta_i$ are the parameters of the QC maxL template of the $i$-th event, and $p^i_{\rm qc}$ is estimated as for \event{} in \cref{sm:significance}: this template is injected into $M_i$ stretches of real noise around the $i$-th event, each injection $j$ is analysed with \XE{} and \XAS{} with the same settings as the event, giving $\Lambda_{ij}$, and $p^i_{\rm qc}$ is the fraction of injections with $\Lambda_{ij}\geq\Lambda_{\rm obs}$ ($\Theta$ is the Heaviside step function). Note that the threshold is the same $\Lambda_{\rm obs}$ of \event{} for all events, since the question is how often any of them would produce a Bayes factor as large as the one that led to the selection of \event{}. Each $p^i_{\rm qc}$ therefore depends on the source parameters, the SNR and the noise conditions of the corresponding event, and we have only measured the one of \event{}, $p^0_{\rm qc}$, with $M_0=280$.

\paragraph*{Lower bound.} The probability of a union of events cannot be smaller than the probability of any of them. Hence

\begin{equation}
p_{\rm global} \geq \max_i p^i_{\rm qc} \geq p^0_{\rm qc} ,
\end{equation}

regardless of any statistical dependence between the events. This is relevant because, although the events lie in different data segments and their noise fluctuations should be approximately independent, correlations could arise from non-stationary noise, persistent instrumental features or systematic uncertainties common to all analyses (e.g.\ waveform systematics). The local probability $p^0_{\rm qc}$ is therefore a lower bound on the global one, and the corresponding $\approx 2.7\sigma$ an upper bound on the global significance of \event{}.

\paragraph*{Independence.} 

The events of Ref.~\cite{Razkin2026} are separated by days to years, whereas the detector noise is correlated only over much shorter timescales, and each event is analysed on its own data segment, with its own PSD estimated from the data around it. It is standard in gravitational-wave data analysis to ssume the noise in each segment as stationary and Gaussian, fully characterised by its PSD. The noise realisations, and hence the exceedances $A_i$, are therefore expected to be approximately independent. Residual correlations could arise from long-lived instrumental features shared by events of the same observing run. Waveform systematics common to all analyses, instead, act deterministically for given source parameters, so they mainly shift the individual $p^i_{\rm qc}$ rather than correlating the outcomes of different events. Assuming independence,

\begin{equation}
p_{\rm global} = 1-\prod_{i=0}^{N-1}(1-p^i_{\rm qc}) .
\end{equation}

In this case, the lower bound above can be seen explicitly. Labelling \event{} as $i=0$,

\begin{equation}
p_{\rm global} = 1-(1-p^0_{\rm qc})\underbrace{\prod_{i=1}^{N-1}(1-p^i_{\rm qc})}_{\pi} ,
\end{equation}

and since every factor of $\pi$ lies between 0 and 1, $0\leq\pi\leq1$. Thus $p_{\rm global}\geq 1-(1-p^0_{\rm qc}) = p^0_{\rm qc}$, with equality only if $p^i_{\rm qc}=0$ for all the other events, i.e.\ if none of them could produce such a Bayes factor by chance. Every additional event with $p^i_{\rm qc}>0$ decreases $\pi$ and increases $p_{\rm global}$.

\paragraph*{Towards a global estimate.} A realistic estimate of $p_{\rm global}$ requires accounting for the source parameters and noise conditions of each event. We identify two approaches. (i) Event-specific injection campaigns: QC injections with the maxL parameters of each event into the noise around it, as done here for \event{}, give each $p^i_{\rm qc}$, which can be combined with the equation above under the independence approximation. (ii) Simulation of the selection procedure: synthetic catalogues of $N$ QC events reproducing their source parameters and noise conditions are analysed as in Ref.~\cite{Razkin2026}, and for each one the maximum Bayes factor, $\Lambda_{\max}=\max_i\Lambda_i$, is computed. Its distribution is the null distribution of the selected candidate, $p_{\rm global}=P(\Lambda_{\max}\geq\Lambda_{\rm obs}\mid H_{\rm qc})$, and it includes both the selection bias and any correlation present in the simulations. Either approach requires $\mathcal{O}(10^2)$ injections per event, i.e.\ $\mathcal{O}(10^4)$ parameter-estimation runs for the whole set, and is left for future work.

\end{document}